\documentclass[12pt]{article}
\usepackage{amsmath,amssymb,amsthm,enumitem,natbib,comment,xspace,setspace}
\usepackage[margin=1in]{geometry}
\usepackage[T1]{fontenc}

\usepackage{tgtermes}
\usepackage{cmbright}

\theoremstyle{definition}
\newtheorem{theorem}{Theorem}
\newtheorem{proposition}{Proposition}
\newtheorem{lemma}{Lemma}
\newtheorem{corollary}{Corollary}
\newtheorem{remark}{Remark}
\newtheorem{example}{Example}
\newtheorem{observation}{Observation}

\newtheorem*{excont}{Example \continuedex}
\newcommand{\continuedex}{}
\newenvironment{continuedexample}[1]
  {\renewcommand{\continuedex}{\ref{#1} (continued)}\begin{excont}}
  {\end{excont}}

\usepackage[dvipsnames]{xcolor}
\usepackage{hyperref}
\usepackage[capitalize,nameinlink]{cleveref}
\crefname{example}{Example}{Examples}
\crefname{observation}{Observation}{Observations}
\crefname{footnote}{Footnote}{Footnotes}
\crefname{lemma}{Lemma}{Lemmata}
\crefname{appendix}{Appendix}{Appendices}
\hypersetup{
  colorlinks=true,breaklinks,
  linktoc=section,
  linkcolor=CadetBlue,
  linkbordercolor=white,
  citecolor=Plum,
  urlcolor=RoyalBlue,
  pdfborder = {0 0 1}
}

\newtheorem*{thmsixstar}{Theorem \ref*{thm:hyperplanes}*}
\newcommand{\sixstar}{\hyperref[thm:definable]{Theorem~\ref*{thm:hyperplanes}*}}

\newcommand{\R}{\mathbb{R}}
\title{Indivisibilities and Budget Constraints\\[0.5ex]
\fontsize{15.6}{18.5}\selectfont  \itshape Generic existence of competitive equilibrium, and lessons along the way\thanks{We thank William Thomson, Sean Horan, Alex Westkamp, and the
seminar audience at Universit\'e de Montr\'eal for helpful comments.
Manjunath acknowledges financial support from the Social Sciences and
Humanities Research Council of Canada (grant 435-2023-0761). Tamura
acknowledges financial support from the Mourou--Strickland 2026
program of the Embassy of France in Canada and from LabEx Ecodec
(ANR-11-LABX-0047).
The research and the writing of this paper involved interaction with
   Anthropic's Claude (Fable 5, 5.1 and 5.2) throughout. We have
  verified its contributions and take responsibility for all of the
  paper's content.}
}
\author{Vikram Manjunath\footnote{U of 0. E-mail: {\tt vikram@dosamobile.com}}
\and Yuki Tamura\footnote{\'Ecole Polytechnique, CREST, IP Paris. E-mail:
{\tt yuki.tamura@polytechnique.edu}}}
\date{\today}

\begin{document}
\maketitle
\begin{abstract}
  We study exchange economies where each agent is endowed with and
  consumes at most one indivisible item and a non-negative amount of
  money. Due to the lower bound on the consumption of money, a
  competitive equilibrium may not exist. However, we show that one
  typically does. For arbitrary continuous utilities that are strictly
  increasing in money, the set of money endowments for which a
  competitive equilibrium exists is dense. For a broad class of
  utilities (\emph{definable}), a competitive equilibrium
  exists for generic money 
  endowments. This class includes quasi-linear utilities and, more
  generally, those described by finite formulas involving arithmetic
  operations, exponentials, and logarithms. As steps towards proving
  these results, we show that the weak core coincides with the set of
  quasi-equilibrium allocations under positive money endowments,
  characterize efficient quasi-equilibrium allocations, and prove a
  second welfare theorem. 
\end{abstract}
\section{Introduction}\label{sec:intro}

We study a model of exchange with indivisible items and a
divisible good, money. Agents are endowed with  and consume items and money. Each of them has a utility function that is  continuous
and strictly increasing in money.
The key features of the model are that each agent starts with and ends with
at most one item and a non-negative amount of money, as might
be the case when agents trade housing,  jobs, or even
 kidneys.
Because there is a lower bound on the consumption of
money, each
agent faces a budget constraint: what she pays for an item cannot
exceed the sum of her money endowment and what she receives for the
item she is
endowed with. So her income is endogenous as it depends on the
price of the item she owns.

If the amount of money is high enough, given agents' preferences,
budget constraints do not bind, and a
competitive equilibrium exists \citep{quinzii1984ijgt,gale1984ijgt}. The same is true of the
closely related bipartite markets with buyers and sellers  
\citep{shapleyshubik1971ijgt,crawfordknoer1981ecta,kaneko1982jme,kelsocrawford1982ecta,demangegale1985ecta}.
However, when the lower bound may bind, a competitive equilibrium may
not exist \citep{wako1991ier}.
The following simple  example, which we will return to
throughout the introduction,  demonstrates this. There are three agents, each with a quasi-linear utility function and endowed with one unit of money. Agent 1 is
endowed with an item that she values at 1 and that agents 2 and 3
each value at 2. The items that agents 2 and 3 are endowed with are
worth nothing to anyone. Items 2 and 3 must have the same
price, which we may set to zero. If the price of item 1 does not exceed 1, both agents 2 and 3 only demand a bundle containing  item 1. If it is more than 1, neither can
afford it, while agent 1 would rather sell it than keep it. No price
clears the market.\footnote{If item 1 were divisible, a price of
  2 would clear the market, with agents 2 and 3 each buying half of
  it.} We ask how representative this example is.  Does a competitive 
equilibrium usually exist in this model, or does it usually fail to?

We show that a competitive equilibrium typically does exist. Fix the
agents' utilities and consider the money endowments at which there is
no competitive equilibrium. If utilities are quasi-linear, this set
is contained in finitely many hyperplanes (\cref{thm:hyperplanes}).
In the example, it is contained in the set of money endowments where
agents 2 and 3 are endowed with exactly the same amount of money. In
particular, a competitive equilibrium exists whenever agents 2 and 3
are endowed with different amounts of money. More
generally, if utilities are \emph{definable}, which is the case for
any utilities given by formulas that involve arithmetic operations,
exponentials and logarithms, then a competitive equilibrium exists for
generic endowments of money (\sixstar). That is, the set of endowments
where existence fails is nowhere dense and has Lebesgue measure zero.
Finally, for arbitrary utilities that are
continuous and strictly increasing in money, the money endowments at
which a competitive equilibrium does exist are dense
(\cref{thm:densexist}).
While it is clear that the pathology of the simple example stems from
a tie between the incomes of
agents 2 and 3, it is not as obvious that this is the only source of
trouble since incomes are endogenous. 

To prove these results, we start from the one set that we know 
to be nonempty at every economy in this model, the weak core. We  move from
it to a competitive equilibrium in a sequence of steps: from the weak
core to quasi-equilibrium, from an arbitrary quasi-equilibrium to an
efficient 
one, from an efficient allocation to a competitive equilibrium after
transfers of money, and from there to existence for generic money
endowments. Each step produces a result that is interesting in its
own right.

If agents' endowments of money are large enough, relative to their preferences,  the weak core, the strict core, and  the set of competitive
equilibrium allocations all coincide.  The latter two always coincide,
even if budget constraints can bind \citep{wako1991ier}.
So the question of  existence of a competitive
equilibrium is the question of  existence of a strict core allocation.
However, as we see above, such allocations might not exist.
 This leaves the
weak core as a possible starting point, since it is nonempty
\citep{quinzii1984ijgt}. Our 
first step is to understand what decentralized notion the weak core
corresponds to (\cref{thm:weakequivalence}).

The notion we need turns out to be that of a
\emph{quasi-equilibrium}: a price vector and an 
allocation such that each agent's bundle is
at least as good as her endowment and any other bundle that costs
strictly less than her income.\footnote{It is equivalent to a
  \emph{compensated equilibrium} of   \cite{arrowhahn1971} when each
  agent has a positive endowment of money. While it is like a
  quasi-equilibrium of \cite{debreu1962ier} in spirit, it differs
  because of the 
  non-convexity of consumption sets in our model.} Unlike at a competitive
equilibrium, an agent may prefer a bundle that costs exactly her
income. In the example, suppose that agent 2 buys item 1 at a price
of 1 while agent 3 keeps her endowment. Agent 3 would rather buy the
same bundle as agent 2  at this price, so this is not a 
competitive equilibrium. However, agent 3 can only barely
afford it, so it is a
quasi-equilibrium. Each weak core allocation is a quasi-equilibrium
allocation and, if each agent is endowed with a positive amount of
money, each quasi-equilibrium allocation is in the weak core as well
(\cref{thm:weakequivalence}). 

In a convex economy, a quasi-equilibrium is a competitive equilibrium
if each agent can afford a bundle that costs less than her income.
This is not so in our model, even if each agent is endowed with a positive
amount of money. An agent may be rationed, as agent 3 is. She
can afford a bundle that she prefers but does not get it. Equilibrium
notions with rationing have been considered for  bipartite
markets where buyers have budget constraints
\citep{talmanyang2015ijgt,vanderlaanyang2016jmid,heringszhou2022ier},
and in economies where all goods are indivisible and agents are
endowed with fiat money \citep{florigrivera2017jme}.
In such bipartite markets, where budgets are exogenous, the
outcomes of an equilibrium with rationing are  the stable
outcomes \citep{heringszhou2022ier}. \cref{thm:weakequivalence} is the
counterpart for our model, where incomes are endogenous.
In the multi-item
case, quasi-equilibrium allocations coincide with the stable set under
net substitutable utilities
\citep{jagadeesanteytelboym2023}.

A quasi-equilibrium allocation need not be Pareto efficient,
although it is weakly Pareto efficient if each agent is endowed with a positive amount of money. In the
example, there is a quasi-equilibrium without trade where the price of
agent 1's item is 1 and the other items are priced at zero. In this
equilibrium, agents 2 and 3 are both rationed as they would both
prefer to purchase item 1, but neither gets it. Our second step is to
show that such rationing is the only source of inefficiency. A
quasi-equilibrium allocation is efficient if and only if no group of
agents can exchange the items that they consume, at the fixed
quasi-equilibrium prices, so that one of them gains and none loses
(\cref{thm:eff}). Such exchanges lead from any quasi-equilibrium to an
efficient one at the same prices. So an efficient quasi-equilibrium
exists.
Unlike at a competitive equilibrium, reaching an efficient allocation  may require such coordinated exchanges. 

The third step is a second welfare theorem: an allocation is Pareto
efficient if and only if it is a competitive equilibrium allocation
with transfers  (\cref{thm:swt}).
This is known for those efficient allocations where each agent
strictly prefers her bundle to every bundle with no money 
\citep{svensson1983ecta,baldwinetal2023jpe} and we extend it to all
efficient allocations in our setting. In fact, in a broad class of economies with
indivisible goods where individual rationality ensures consumption of  interior bundles,  the second welfare theorem is equivalent to the
existence of a competitive  equilibrium at every endowment
\citep{baldwinetal2023jpe}. Here, the second welfare 
theorem holds even though existence
fails. 
We prove this using standard tools of linear programming duality, as
in the assignment game \citep{shapleyshubik1971ijgt}.

The fourth step combines the previous two. If each agent is endowed
with a positive amount of money, then the transfers needed to turn a
Pareto efficient quasi-equilibrium into a competitive equilibrium can
be arbitrarily small (\cref{lem:smalltransfers}). In
the example, if any small amount $\varepsilon>0$ of money is
transferred 
from agent 1 to agent 2, then agent 2 buying item 1 at the price
$1+\varepsilon$ is a competitive equilibrium, as agent 3 cannot afford
it. 
Since an efficient quasi-equilibrium exists at every economy, a
competitive equilibrium exists on a dense set of money endowments
(\cref{thm:densexist}). One way to interpret this result is as
existence of an  \emph{approximate}
competitive equilibrium, one where there is some perturbation of the
endowments of money. Approximate equilibrium, including approximate feasibility, has been
an approach to dealing with nonexistence 
\citep{starr1969ecta,dierker1971ecta,broome1972jet}.\footnote{Other
  approaches include continua of agents
  \citep{mascolell1977jet,yamazaki1981ecta}, or trading lotteries
\citep{gulpesendorferzhang2019wp}.}
Read this way, our results give  approximation  only on agents' budget
constraints while feasibility remains exact.

The last step is from density to generic existence. For each
assignment of the items, the set of money endowments at which there
is a competitive equilibrium with that assignment is described by
finitely many inequalities. If utilities are quasi-linear, these
inequalities are linear. The complement of a finite union of such
sets, if it has empty interior, is contained in finitely many
hyperplanes (\cref{thm:hyperplanes}). For
definable utilities, the same argument yields a nowhere dense set of
measure zero (\sixstar).\footnote{Definable sets have been used to
  show  generic properties of equilibria without differentiability
  \citep{blumezame1992,richterwong2000jme,kubler2007ecta}.}

The closest results are for markets with fiat money, which
has no inherent value. So each agent's income is fixed and 
she spends all of it. If each agent purchases a  probability
distribution over 
items, a competitive equilibrium from equal incomes exists
\citep{hyllandzeckhauser1979jpe}, and this approach extends to
priorities, constraints, and endowments
\citep{le2017ijet,heetal2018aejmicro,echeniqueetal2021jet,echeniqueetal2021aer}.
For deterministic allocation, an equilibrium from
equal incomes may not exist, for the same reason as in our example.
However, even when agents consume  bundles of items, an approximate
equilibrium exists, where incomes are slightly unequal and markets clear up to
a small error \citep{budish2011jpe}.
In some special cases, such as that of two agents with additive valuations, an exact equilibrium exists for generic budgets
\citep{babaioffetal2021mor,babaioffetal2019fat,babaioffetal2019beyond}.
Similarly, with a continuum of agents, a rationing equilibrium is a competitive equilibrium for
generic endowments of fiat money \citep{florigrivera2017jme}. In our
model, money is a real good that agents value, incomes are endogenous,
and generic existence is for any finite number of agents.

Our results are for agents who each consume one item. They
cover bipartite markets with buyers and sellers, which are special
cases of our model (\cref{rem:bipartite}). With one item per agent,
substitutability is not at issue, so budget constraints are the
obstacle to existence.  If agents
consume multiple items, a competitive equilibrium may fail to exist for
an open set of money endowments, even with ``net substitutable'' utilities \citep{jagadeesanteytelboym2023}, so
even our density result does not hold. 

These results matter for some consequential markets. Money is
usually banned in the exchange  of items like  public housing and
organs for transplant. In New York City, many public housing 
  apartments are underoccupied while many households wait for one
  \citep{ibo2017nycha}. If money were allowed, a household that needs
  more space could compensate one that is willing to move.
A majority of the respondents to a
  survey of US voters state that they would be more willing to donate
  a kidney if paid for it \citep{petersetal2016jamasurg}. 
To understand what such a market would be like with money,
we need a model where each agent starts and ends with at most one item, and
where we assume neither that agents are endowed with effectively
boundless money, nor that they would be unwilling to spend all of what
they have. Such a model is what this paper is about.
Earlier results for this setting show only that a competitive
equilibrium may not exist \citep{wako1991ier}. Ours say that
competitive markets nevertheless work, in the sense that a competitive
equilibrium typically exists, its allocation is efficient, and each
efficient allocation is a competitive equilibrium allocation after a
redistribution of money. 
So unless a ban on money is an end in
itself, as it is when the use of money is repugnant
\citep{roth2007jep}, there may be better ways  to reach  a
desirable allocation.

The remainder of the paper is organized as follows. In
\cref{sec:model} we present the model. \cref{sec:equiv} contains the
equilibrium equivalences for the weak and the strict cores, \cref{sec:eff} the
characterization of efficient quasi-equilibria, \cref{sec:swt} the
second welfare theorem, and \cref{sec:generic} the results on
existence. We discuss 
generalization to the multi-item setting, economies without money,  computation, and large markets
in \cref{sec:discussion}.

\section{Model}\label{sec:model}

We consider markets where individuals trade indivisible goods, which we call ``items'', and a divisible good that we call ``money.'' Let   $N$ be a finite set of agents, which we represent by $\{1, \ldots, n\}$.  Each $i\in N$  owns $\omega_i\in \R_+$ units of money and an item. We identify each item with the agent who owns it, writing $i$ to denote the item that $i$ owns.
Each $i\in N$ consumes a \emph{bundle} $x_i = (m_i,j)\in \R_+\times N$
containing $m_i$ units of money and the item $j$. Thus, $i$'s
consumption set is   $X = \R_+ \times N$.  We represent her preferences over  $X$ by a utility function  $u_i \colon X \to
\R$. 
We make one assumption on preferences throughout the paper: for each
pair $i,j\in N$, $u_i(\cdot, j)$ is continuous and strictly increasing
in money.\footnote{We do not assume that money can compensate an agent
  for the switch from one item to another, unlike earlier papers like
  \cite{quinzii1984ijgt}. So utility may be
  bounded, as in $u_i(m,j) = v_{ij} - e^{-m}$ for some $v_{ij} \in
  \mathbb R$.}
It is without loss of generality that each agent owns, and
consumes, exactly one item. An agent who starts or ends without an
item can be taken to own, or to consume, a dummy item.\footnote{A dummy item is a proxy for not consuming any item. We accommodate this in our model by way of    items that
  we designate as  reference points. The only requirement is that if there is more than one dummy item, each agent be
  indifferent between them when they come with the same
  amount of money. Whether, at a given amount of money $m$, a real item is a ``good'' or ``bad'' for a given agent depends on whether she prefers the real item with $m$ units of money or a dummy item with the same amount of money.}

We identify an \emph{economy} by  an endowment of money and a profile of utilities:  $(\omega, u) = ((\omega_i)_{i\in N},(u_i)_{i\in N})$.

In examples and in one of our results, we consider 
  \emph{quasi-linear} utilities: for each $i\in N$, there is $v_i\in \mathbb
  R^N$ such that, for each bundle $(m,j)\in X$, $u_i(m,j) = 
  v_{ij}+m$. When $i$ has such a utility function, we refer to $v_{ij}$
  as $i$'s \emph{valuation} of $j$.

An \emph{assignment} of the items is a permutation $\sigma:N\to N$,
which indicates that each $i\in N$ receives  item $\sigma(i)$.  An
\emph{allocation} specifies a bundle  for each
agent: it is a vector $x = (x_i)_{i\in N} =
(m_i,\sigma(i))_{i \in N}\in X^N$ such that  $\sum_{i\in
  N}m_i\leq \sum_{i\in N}\omega_i$ and  $\sigma$ is an assignment. We
also write $x = (m,\sigma)$ and use whichever notation is convenient. 

\paragraph{The Core}
The members of a coalition $S\subseteq N$ can  distribute their
resources among themselves.  An \emph{$S$-assignment} is a permutation
$\sigma^S:S\to S$. An \emph{$S$-allocation} is $x^S = (m^S,\sigma^S)$,
where $\sigma^S$ is an $S$-assignment and $m^S \in \R^S_+$ is such
that  $\sum_{i\in S}m^S_i \leq \sum_{i\in S}\omega_i$. It specifies
for each $i\in S$ the bundle $x^S_i = (m^S_i, \sigma^S(i))$. Let
$A(S)$ denote the set of $S$-allocations. The set of all allocations
is, of course, $A(N)$. 

Given $ x \in  A(N)$, the members of $S\subseteq N$ \emph{weakly block
  $ x$} if there is $x^S\in A(S)$ such that for each $i\in S$,
$u_i(x^S_i) \geq u_i(x_i)$ with strict inequality for at least one
$i\in S$. They  \emph{strictly block $x$} if each inequality holds
strictly. 
An allocation $x$ is  
 \emph{individually rational} if no individual agent strictly blocks it. 
 
The \emph{strict core} is the set of allocations that no coalition
weakly blocks. The \emph{weak core} is the set of allocations that no
coalition  strictly blocks. The weak core contains the strict core, and every weak core allocation is individually rational.
In our model, the weak core is always nonempty
\citep{quinzii1984ijgt}.\footnote{\cite{quinzii1984ijgt} uses Scarf's Theorem to show that the weak core in this model is nonempty as long as every agent's utility function is continuous and weakly increasing in money.}
The strict core, however, may be empty  \citep{wako1991ier}, as shown in the  following example.

\begin{example}\label{ex:emptycore}
Let $n = 3$ and $\omega = (1,1,1)$. Each agent has a  quasi-linear utility function, with valuations as follows:
\[
\begin{array}{c|ccc}
     & 1 & 2 & 3\\ \hline
    v_1 & 1 & 0 & 0  \\
    v_2 & 2 & 0 & 0  \\
    v_3 & 2 & 0 & 0  \\
\end{array}
\]
The utilities from the endowments are $(2,1,1)$. At each allocation, the utilities add up to at most 3 plus the valuation of item 1 by the agent who receives it.

\emph{The strict core is empty.} Suppose $x =(m,\sigma)$ is in the strict core. It is individually rational. If $\sigma(1) = 1$, utilities add up to at most 4, so they are $(2,1,1)$. Then $m = (1,1,1)$, and agents 2 and 3 have items that they value at zero. Agents 1 and 2  weakly block: agent 1 receives the bundle $(2,2)$ and agent 2 receives $(0,1)$.\footnote{By $(2,2)$, we mean a bundle consisting of 2 units of money and item 2.} Agent 2 gains and agent 1 is indifferent. If $\sigma(2) = 1$, utilities add up to at most 5. Agent 2 has utility at least 2, since she has item 1, and by individual rationality agent 1 has at least 2 and agent 3 at least 1. So utilities are $(2,2,1)$: agent 2 has no money, and agent 3 has one unit of money and an item that she values at zero. Agents 1 and 3  weakly block: agent 1 receives $(2,3)$ and agent 3 receives $(0,1)$. The case $\sigma(3)=1$ is symmetric.

\emph{The weak core is not empty.} Let $x^* = (m^*,\sigma^*)$ with $m^* = (2,0,1)$ and $\sigma^* = (2,1,3)$. The three agents'  utilities are $(2,2,1)$. Suppose  $S\subseteq N$  strictly blocks $x^*$. If $1 \notin S$, its members receive items they value at zero, and their money adds up to at most $|S|$. However,  their utilities  at $x^*$ also sum to  at least $|S|$. If $1 \in S$, then 1's utility from blocking is greater than 2.
To join $S$, $2$'s utility would have to be greater than 2 and 3's greater than 1. For  agent 1 to  keep item 1 while blocking, she must receive more than 1 unit of money,  and since each  other member of $S$ would  receive an item of zero value, that member would have to receive more than one unit of money as well. Together they would need more than $|S|$ units. If $1$ does not retain item 1, then another member of $S$ receives it and agent 1 would have to receive more than two units of money with the third member, if there is one, also receiving more than one unit of money.  Together they would need more than $|S|$ units. In each case the money of $S$, would not suffice.
\end{example}

\paragraph{Equilibrium}
We normalize the price of money to 1 and let a price vector be $p \in \R^N$ where $p_j$ is the price of item $j$. The \emph{budget set} of $i\in N$ at $p$ is
\[
B_i(p) = \{(m_i,j)\in X\,|\,
m_i + p_{j}\leq  \omega_i + p_i\}.
\]
The income of $i$ at the prices $p$ is $p_i + \omega_i$, so this is
the set of bundles that she can afford.

Each side of the budget constraint contains the price of one
item. So adding a constant to every price changes no budget set, and
prices are identified only up to an additive constant. This is why we
do not require prices to be non-negative. Any price vector can be
shifted so that the lowest price is zero.

The sign of a price has meaning only relative to the price of a dummy
item, if one exists. If an item costs less than a dummy item, then whoever consumes
it is paid to do so. This is possible because our model has no free
disposal, since each item is consumed by some agent, even an item that is a bad for every agent. To allow free disposal, we may add agents who care only
about money, each endowed with a dummy item, so that they outnumber
the real items. Then, in equilibrium, no item costs
less than a dummy item.

A \emph{competitive equilibrium at $(\omega,u)$} is a pair consisting of a price vector $p$ and an allocation $x$ such that for each $i \in N$, $x_i\in B_i(p)$ and for each $x_i'\in X,$ if $u_i(x_i')  >  u_i(x_i)$ then $x_i'\notin B_i(p)$. That is, $i$'s bundle $x_i$ maximizes $i$'s utility in her budget set at $p$.

Since a competitive equilibrium may not exist \citep{wako1991ier}, we
consider a weaker notion of equilibrium as well. At the price vector
$p$, the interior of $i$'s budget set is
\[
B^\circ_i(p) = \{(m_i,j)\in X\,|\,
m_i + p_{j}<  \omega_i + p_i\}.
\]
A \emph{quasi-equilibrium at $(\omega,u)$} is a pair consisting of a
price vector $p$ and an allocation $x$ such that for each $i \in N$,
$x_i\in B_i(p)$ and for each $x_i'\in X,$ if $u_i(x_i')  >  u_i(x_i)$
then $x_i'\notin B^\circ_i(p)\cup \{(\omega_i,i)\}$. That is, neither
any bundle that costs less than her income at $p$ nor her endowment
gives her higher utility.\footnote{For the case where each agent is
  endowed with a positive amount of money, our definition of a
  quasi-equilibrium is equivalent to the definition of a
  \emph{compensated equilibrium} by \cite{arrowhahn1971} where the
  target utilities are $(u_i(x_i))_{i\in N}$.
  \cite{jagadeesanteytelboym2023} use this notion, with the same
  target utilities, in a model with several items. It is also
  equivalent to a \emph{quasi-equilibrium with transfers} by
  \cite{MWG1995}, where the transfers are set to zero. Our definition
  differs from these only for an agent who is endowed with no money:
  we require that she not prefer her endowment to her bundle, and
  these definitions do not. However, agents' consumption sets in
  our setting are not convex, so the definition of a quasi-equilibrium
  in \cite{debreu1962ier} differs from ours.} For each economy
$(\omega, u)$, every  competitive equilibrium at $(\omega,u)$ is a
quasi-equilibrium at $(\omega,u)$. An allocation is a
\emph{competitive equilibrium allocation at $(\omega,u)$ }, or a
\emph{quasi-equilibrium allocation at $(\omega,u)$ }, if it forms a
competitive equilibrium, or a quasi-equilibrium, at $(\omega,u)$  with
some price vector. 

Since we assume that utilities are strictly increasing in money, at a
quasi-equilibrium $(p,(m,\sigma))$, each agent spends her income: for
each $i \in N$, $m_i + p_{\sigma(i)} = \omega_i + p_i$. Otherwise, for
small enough $\varepsilon > 0$, the bundle $(m_i + \varepsilon,
\sigma(i))$ is in $B^\circ_i(p)$, and she prefers it to
$(m_i,\sigma(i))$. 

\begin{continuedexample}{ex:emptycore}
\emph{There is no competitive equilibrium.} Suppose $(p,(\overline
m,\overline \sigma))$ is a competitive equilibrium. As we have
observed above, each agent spends her income.

Two of the agents consume items 2 and 3, and each of them values both
items at zero. If $p_2 < p_3$, whoever consumes item 3 would prefer to consume item 2 with more money. The
same is true if $p_3 < p_2$. So $p_2 = p_3$. Since prices are
identified only up to an additive constant, let $p_2 = p_3 = 0$. Then
agents 2 and 3 each have an income of 1.

If $p_1 \leq 1$, then  agents 2 and 3 can each afford a bundle with
item 1, which gives utility at least 2. One of them does not consume
item 1. She consumes item 2 or item 3 with one unit of money, so her
utility is 1. This is a contradiction.

If $p_1 > 1$, then neither agent 2 nor agent 3 can afford a bundle
with item 1, so $\overline\sigma(1) = 1$. Then $\overline m_1 = 1$ and
agent 1's utility is 2. She can afford the bundle $(1 + p_1, 2)$,
which has more than two units of money and gives her utility greater
than 2. This is a contradiction.

\emph{A quasi-equilibrium exists.} Recall that we have identified above a weak core allocation $x^*$ for this economy. Let $p^* = (1,0,0)$. Then $(p^*,x^*)$ is a quasi-equilibrium. Agent 1's income is 2. Her bundle $(2,2)$ costs 2. Her bundle and her endowment each give her utility 2, and each bundle that costs less than 2 gives her utility below 2. Agents 2 and 3 each have an income of 1. A bundle that costs less than 1 has an item valued at zero and less than one unit of money. Agent 2 consumes $(0,1)$, which costs 1 and gives her utility 2. Agent 3 consumes her endowment. She prefers the bundle $(0,1)$ to it, and this bundle costs exactly her income. 

The no-trade allocation, where each agent consumes her endowment, also forms a quasi-equilibrium with $p^*$. There, both agent 2 and agent 3 prefer $(0,1)$ to their bundles. 
\end{continuedexample}

Our main contribution is to show that the pathology of the example is very special and that a typical economy does have a competitive equilibrium. 

The emptiness of the strict core and the lack of a  competitive equilibrium  in \cref{ex:emptycore} is not a coincidence. Neither is it a coincidence that the weak core allocation $x^*$ is a quasi-equilibrium allocation. We turn to these relationships next as the first step towards our main result.

\section{The weak core and quasi-equilibrium}\label{sec:equiv}
We relate the weak core to the set of quasi-equilibrium allocations. 
While every weak core allocation is a quasi-equilibrium allocation no
matter what $\omega$ is, the other direction holds if every agent has
a positive endowment of money.\footnote{\label{fn:qeir}When no agent is endowed with
  a positive amount of money, the interior of every agent's budget set
  is empty when we set every item's price to zero. So, the optimality part of the definition of a quasi-equilibrium only requires that every agent  chooses a bundle no worse than her endowment. So, any individually rational allocation is a quasi-equilibrium allocation.}
Since the weak core is nonempty \citep{quinzii1984ijgt},
\cref{thm:weakequivalence} implies that a quasi-equilibrium exists.

\begin{theorem}\label{thm:weakequivalence}
The set of quasi-equilibrium allocations contains the weak core.
    If $\omega \in \mathbb R^N_{++}$, they coincide.
\end{theorem}

Analogous to 
\cref{thm:weakequivalence}, but even when agents may have zero endowments of money, the strict core and the set of competitive equilibrium
allocations coincide.
\begin{theorem}[\citeauthor{wako1991ier}, \citeyear{wako1991ier}]\label{thm:strictequivalence}
The strict core coincides with the set of competitive equilibrium allocations.
\end{theorem}

\cite{quinzii1984ijgt}  proves a version of \cref{thm:strictequivalence}  under an ``indispensability'' assumption on utilities: every agent
would rather consume her endowment than another agent's item with no
money. Indispensability  also  guarantees that the strict and weak core
coincide. \cite{wako1991ier}  shows that the
strict core and competitive equilibrium allocations  coincide even
without this assumption, though the strict core may be empty. Our
proof of 
\cref{thm:weakequivalence} follows the same structure as that of
\cite{quinzii1984ijgt},  extended to handle zero-money consumption
bundles without  indispensability. The same lemmata of that proof also
deliver an alternative proof to \cref{thm:strictequivalence}. This
helps draw the connection between the two results, highlighting the key difference between the two equilibrium notions. Importantly, it gives insights into why existence of the stronger form sometimes fails.

For the rest of this section, fix an economy $(\omega,u)$ and an
allocation $x = (m,\sigma)\in A(N)$. To complete the proof(s), we will
first describe conditions on a price vector for it to form a
quasi-equilibrium or competitive equilibrium with $x$ (\cref{lem:equilibrium-star}). Then, we will
define a directed graph on vertices $N$, and give conditions on cycles of this
graph for $x$  to be in the weak or  strict core (\cref{lem:corecycle}). Finally, we will 
relate the conditions on prices to the conditions on cycles to
conclude (\cref{lem:priceconstruction}). 

\paragraph{Compensations} For each pair $i,j\in N$, let 
\[
m_{ij} =\left\{\begin{array}{ll}
\min\{m_i'\in \mathbb R_+\,|\, u_i(m_i', j)\geq u_i(x_i)\}     &  \text{if there is }m_i'\in \mathbb R_+\text{ such that }u_i(m_i', j)\geq u_i(x_i)\\
+\infty     & \text{otherwise.}
\end{array}\right.
\]
This is the least amount of money a bundle containing item $j$ would need to have for agent $i$ to give up $x_i$. If $m_{ij}$ is $+\infty$, it means that no amount of money would induce $i$ to switch from $x_i$.

When the value of $m_{ij}$ is driven by the non-negativity constraint,
meaning that  $m_{ij} = 0$ while $u_i(0, j) > u_i(x_i)$, we say that
$(i,j)$ is a \emph{constrained pair}.\footnote{These
  compensations only depend on $x$, and not on the endowments of money. This turns out to be useful to prove subsequent results.}
The following observations about these compensations turn out to be useful.
\begin{observation}\label{obs:compensations}
For each pair $i,j\in N$ and each $m'_i \in \R_+$,  \begin{enumerate}[itemsep=0pt, topsep=2pt]
    \item $u_i(m'_i, j)\geq u_i(x_i)$ if and only if $m_i' \geq
      m_{ij}.$ A bundle with item $j$ can only be at least as good
      as $x_i$ if it contains at least $m_{ij}$ units of money.
    \item If $(i,j)$ is not constrained, then $u_i(m'_i, j)>u_i(x_i)$
      if and only if $m_i'> m_{ij}$. If, in addition, $m_{ij} <
      +\infty$, then $u_i(m_{ij}, j)= u_i(x_i)$. A bundle containing
      item  $j$ only beats $x_i$ if it contains more than $m_{ij}$
      money and $i$ is indifferent if it contains exactly $m_{ij}$ units of
      money. 
    \item $m_{i\sigma(i)}=m_i$, and $(i,\sigma(i))$ is not
      constrained. Since $i$ is assigned $\sigma(i)$, $(i,\sigma(i))$
      is not constrained. 
\end{enumerate}
\end{observation}

We first restate what it means, in terms of compensations and constrained pairs, for a price vector to form a competitive equilibrium or quasi-equilibrium with $x$.
Given $p\in \mathbb R^N$, consider the following inequalities for each
pair $i,j \in N$:
\begin{equation*}
    m_{ij} + p_j \geq \omega_i + p_i. \tag{$*ij$}
\end{equation*}
Since $\omega, p\in \mathbb R^N$,  $(*ij)$ holds trivially whenever  $m_{ij} = +\infty$.

\begin{lemma}\label{lem:equilibrium-star}
    Let $p\in \mathbb R^N.$
\begin{enumerate}[label=(\roman*), itemsep=0pt, topsep=2pt]
\item $(p, x)$ is a quasi-equilibrium if and only if, for each $i\in N$, $(i,i)$ is not constrained and for each pair $i,j \in N$, $(*ij)$ holds.
\item $(p, x)$ is a competitive equilibrium if and only if, for each
  pair  $i,j \in N$, $(*ij)$ holds and if  $(i,j)$ is constrained then the inequality   $(* ij)$ is strict.
\end{enumerate}
\end{lemma}
\begin{proof}
$(\Rightarrow)$
If there is $i\in N$  with $(i,i)$ is constrained, then $u_i(\omega_i,i)\geq u_i(0,i) >u_i(x_i)$, so  $(p,x)$ is not a quasi-equilibrium.

Suppose there are  $i,j\in N$ for which  $(*ij)$ fails.
Then $m_{ij} < +\infty$ and $m_{ij} + p_j < \omega_i + p_i$. So there is
$\varepsilon > 0$ such that $(m_{ij}+\varepsilon, j) \in B^\circ_i(p)$. By monotonicity of
$u_i$ in money,
$u_i(m_{ij}+\varepsilon, j) > u_i(m_{ij}, j) \geq u_i(x_i)$. So $(p,x)$ is neither a
quasi-equilibrium nor a competitive equilibrium.

Suppose there is a pair $i,j\in N$ such that  $(i,j)$ is constrained and
$(*ij)$ holds with equality. Then $m_{ij} = 0$, $(0, j) \in B_i(p)$ and
$u_i(0, j) > u_i(x_i)$. So $(p,x)$ is not a competitive equilibrium.

$(\Leftarrow)$ Suppose  that, for each pair $i,j\in N$, $(*ij)$ holds. Summing $(*k\sigma(k))$ over $k\in N$, by \cref{obs:compensations}, 
$\sum_{k \in N} (m_k + p_{\sigma(k)})  =
 \sum_{k \in N} (m_{k\sigma(k)} + p_{\sigma(k)})  \geq 
 \sum_{k \in N} (\omega_k + p_k)$. Since $\sigma$ is a permutation and $\sum_{k\in N} m_k \leq \sum_{k \in N}\omega_k$, the reverse inequality also holds. So, for each $i \in N$, $(*i\sigma(i))$ holds with equality:
\begin{equation}\label{eq:spend}
m_i + p_{\sigma(i)} = \omega_i + p_i.
\end{equation}
Thus, $x_i \in B_i(p)$.

Let $i\in N$ and $(m_i',j)\in X$ be such that $u_i(m_i',j) > u_i(x_i)$. By \cref{obs:compensations}, $m_{ij} < +\infty$ and $m_i' \geq m_{ij}$.

\emph{Part (i).} Suppose no $(i,i)$ is constrained. By $(*ij)$, $m_i' + p_j \geq m_{ij} + p_j \geq \omega_i + p_i$. So
$(m_i',j) \notin B^\circ_i(p)$. It remains to show that $(m_i',j) \neq (\omega_i,i)$. Suppose that $u_i(\omega_i, i) > u_i(x_i)$. Then $\omega_i \geq m_{ii}$. By $(*ii)$, $m_{ii} \geq \omega_i$. So $\omega_i = m_{ii}$. Since $(i,i)$ is not constrained, $u_i(m_{ii}, i) = u_i(x_i)$ by \cref{obs:compensations}. So $u_i(\omega_i,i) = u_i(x_i)$, a contradiction. Thus $(p,x)$ is a quasi-equilibrium.

\emph{Part (ii).} Suppose, in addition, that $(*ij)$ is strict for each constrained pair. If $(i,j)$ is constrained, then $m_i' + p_j \geq m_{ij} + p_j > \omega_i + p_i$. If $(i,j)$ is not constrained, then $m_i' > m_{ij}$ by \cref{obs:compensations}, so $m_i' + p_j > m_{ij} + p_j \geq \omega_i + p_i$. In both cases $(m_i',j) \notin B_i(p)$. So $(p,x)$ is a competitive equilibrium.
\end{proof}

\paragraph{The Blocking Graph} 
The \emph{blocking graph} is a complete directed graph on $N$. We associate each edge
$(i, j)\in N\times N$ with a \emph{length} $l_{ij}$, which we define
below. Fixing  $L > \sum_{i\in N}\omega_i$,
for each pair $i,j\in N$,  set
\[
l_{ij} =\left\{\begin{array}{ll} m_{ij} - \omega_i &\text{if }m_{ij}
                                                      < +\infty\\
                 L & \text{otherwise}.
                 \end{array}\right.
\]
This is the amount of money required, beyond $i$'s endowment, for $i$
to accept $j$'s item, if such an amount exists, or  $L$ if no amount
of money could induce $i$ to accept $j$. We
say that the edge $(i,j)$ is a \emph{constrained edge} if $(i,j)$
is a constrained pair.\footnote{If  $(i,j)$ is a constrained edge, then
$l_{ij} = -\omega_i$.} 
A \emph{cycle} of this graph is a list of $s$ distinct agents
$i_1,\dots,i_s$. We write  $i_{s+1} = i_1$.
 The length of a cycle $C$, which we denote $l(C)$, is
the sum of the lengths of its edges. 

We can decompose any assignment $\overline \sigma$ into disjoint cycles $C_1, \dots, C_s$ where each agent $i\in N$ appears in exactly one of these cycles and is followed by $\overline\sigma(i)$ in it. Conversely,  any list of disjoint trading cycles defines an assignment. 
For each $S\subseteq N$, the  analogous observation holds for
decomposing any $S$-assignment into cycles of agents in $S$.  A
consequence is that if $S$ strictly (weakly) blocks $x$ then there is
some $S'\subseteq S$ such that $S'$ strictly (weakly) blocks $x$ via
some $S'$-allocation   $(\overline m^{S'}, \overline \sigma^{S'})$
where the members of $S'$ trade along a single cycle.
Let $C_1,\dots,C_r$ be the cycles in the decomposition of the $S$-assignment
$\overline\sigma^S$. For each $t$, the agents of $C_t$ exchange items
only among themselves. If the sum of $\overline m^S_i$ over the
agents $i$ of $C_t$ is no more than the sum of $\omega_i$ over the
same agents, then the restriction of
$(\overline m^S,\overline\sigma^S)$ to these agents is an allocation
for them. Since
$\sum_{i\in S} \overline m_i^S \leq \sum_{i\in S}\omega_i$, there is
such a cycle.
If $S$ strictly blocks $x$, the agents of any such cycle strictly
block $x$. If $S$ weakly blocks $x$, there is a cycle   $C_t$ containing an agent 
who gains. If the agents of $C_t$ receive no more money than they are endowed with, they weakly block $x$. Otherwise, the agents of $C_t$ receive more money  than they are endowed with, so there is another cycle $C_{t'}$ whose agents receive
less money than they are endowed with. If they divide the difference
equally among themselves, each of them gains, so the agents of $C_{t'}$
strictly block $x$, and therefore weakly block it. This leads to the
following  observation.

\begin{observation}
    \label{obs:blockingcycle}
There is a coalition that strictly (weakly) blocks $x$  if and only if there is a cycle $C$  such that the agents $S$ in $C$ strictly (weakly) block via an $S$-assignment $\sigma^S$ where each $i\in S$ is followed in $C$ by $\sigma^S(i)$.
\end{observation}

This observation hints at the relationship between cycles of the blocking graph and whether  $x$ is a strict or weak core allocation.

\begin{lemma}\label{lem:corecycle}\
 \begin{enumerate}[label=(\roman*), itemsep=0pt, topsep=2pt]
\item 
 $x$ is in the weak core if and only if
the blocking graph has no negative length cycles, and no cycle  contains only constrained edges.
\item   $x$ is in the strict core if and only if the blocking graph has no negative length cycles, and every  cycle containing a constrained edge has  positive  length.
\end{enumerate}
\end{lemma}
\begin{proof}
  Let $i_1,\dots,i_s$ be a cycle $C$ of the blocking graph. Denote by
  $S$ the set of agents in $C$ and let $\sigma^S$ be the
  $S$-assignment where, for each $t=1,\dots, s$, $\sigma^S(i_t) =
  i_{t+1}$.

We start by showing that $l(C) < 0$ if and only if there is an
$S$-allocation involving $\sigma^S$, $(m^S,\sigma^S)$, such that for
each $i\in S$, $m_i^S > m_{i\sigma^S(i)}$. If  there is $i\in S$ such
  that $m_{i\sigma^S(i)} = +\infty,$ then $l(C) \geq L -  \sum_{i\in S}\omega_i > 0$, by
  choice of $L$. On the other hand, if for each $i\in S$,
  $m_{i\sigma^S(i)} < +\infty,$ then $l(C)  = \sum_{i\in S}
  m_{i\sigma^S(i)} - \sum_{i\in S} \omega_i$. So, $l(C) < 0$ if and
  only if $\varepsilon = \sum_{i\in S} \omega_i - \sum_{i\in S}
  m_{i\sigma^S(i)} > 0$. This is equivalent to saying that
  there is $\varepsilon > 0$ such that $((m_{i\sigma^S(i)} +
  \frac{\varepsilon}{|S|})_{i\in S}, \sigma^S)$ is an $S$-allocation.

  \medskip
  
  \noindent\emph{($\Rightarrow$)}
  Consider any cycle $C$ and define $S$ and $\sigma^S$ from it as
  above. If  $l(C) <0$, then there is $m^S$ such that 
  $(m^S,\sigma^S)$ is an $S$-allocation where, for each $i\in S, m^S_i
  > m_{i\sigma^S(i)}$ meaning that 
  $u_i(m_i^S, \sigma^S(i)) >  u_i(m_{i\sigma^S(i)}, \sigma^S(i)) \geq
  u_i(x_i)$. So $S$ strictly blocks $x$ via   $(m^S,\sigma^S)$.

  If $l(C) = 0$ but every edge in $C$ is constrained, then for each
 $i\in S$, $(i,\sigma^S(i))$ is constrained, and thus  $u_i(0, \sigma^S(i)) >
 u_i(x_i)$. So, $S$ strictly blocks $x$ via $(0,\sigma^S)$. 

 Finally, consider the case where  $l(C) = 0$ and $C$ contains at least
 one constrained edge. For each $i\in S$, let $m^S_i =
 m_{i\sigma^S(i)}$. Then $(m^S, \sigma^S)$ is an $S$-allocation
 because $l(C) = 0$ meaning that $\sum_{i\in S} m_{i\sigma^S(i)} =
 \sum_{i\in S}\omega_i$. For each  $i\in S$, $u_i(m_i^S,\sigma^S(i))=
 u_i(m_{i\sigma^S(i)},\sigma^S(i))\geq u_i(x_i)$, with the last
 inequality being strict along the constrained edge. So $S$ weakly
 blocks $x$.

\medskip
\noindent 
\emph{($\Leftarrow$)} By \cref{obs:blockingcycle}, it suffices to
consider a cycle $C$ of agents $S$ who strictly or weakly block via an
$S$-allocation $(m^S,\sigma^S)$ where $\sigma^S$ is as above. In
either case, for each $i\in S$,
$u_i(m^S_i,\sigma^S(i)) \geq u_i(x_i)$. So, by
\cref{obs:compensations}, $m_{i\sigma^S(i)} \leq m^S_i < +\infty$.
Since $\sum_{i\in S} m^S_i \leq \sum_{i\in S}\omega_i$, we have
$l(C)\leq 0$.

Suppose that $S$ strictly blocks $x$. If some edge
$(i,\sigma^S(i))$ of $C$ is not constrained, then
$m^S_i > m_{i\sigma^S(i)}$ by \cref{obs:compensations}, so $l(C) < 0$.
Thus, $l(C) < 0$ or every edge of $C$ is constrained.

Suppose that $S$ weakly blocks $x$ and that $l(C) = 0$. Then
for each $i\in S$, $m^S_i = m_{i\sigma^S(i)}$. Let $i\in S$ be such
that $u_i(m^S_i,\sigma^S(i)) > u_i(x_i)$. By \cref{obs:compensations},
$(i,\sigma^S(i))$ is constrained. So $l(C) < 0$, or $l(C) = 0$ and $C$
contains a constrained edge.
\end{proof}

To complete the proof, we show that the cycle conditions of  \cref{lem:corecycle} hold if and only if we can construct  prices satisfying the conditions of \cref{lem:equilibrium-star}.

\begin{lemma}\label{lem:priceconstruction}\
 \begin{enumerate}[label=(\roman*), itemsep=0pt, topsep=2pt]
\item There is $p\in \mathbb R^N$ that satisfies $(*ij)$ for each
  pair $i,j\in N$ if and only if
the blocking graph has no negative length cycles.
\item There is $p\in \mathbb R^N$ that satisfies $(*ij)$ for each
  pair  $i,j \in N$, strictly if  $(i,j)$ is constrained, if and only if the blocking graph has no negative length cycles, and every  cycle containing a constrained edge has positive  length.
\end{enumerate}
\end{lemma}
\begin{proof}
Let $p \in \R^N$. For each pair $i, j\in N$ such that $m_{ij}<+\infty$,  $(*ij)$ is equivalent
to 
\begin{equation}\label{eq:lengthprice}
    l_{ij} +p_j   \geq p_i,
\end{equation}
and $(*ij)$ is strict if and only if \eqref{eq:lengthprice} is strict.

\noindent \emph{($\Rightarrow$)} Suppose  $p$ satisfies \eqref{eq:lengthprice}
for each edge $(i,j)$  of the blocking graph where $m_{ij} < +\infty$. Consider any cycle $C$. If it contains an edge $(i,j)$ with $m_{ij} = +\infty$ then
$l(C) \geq L - \sum_{i\in N} \omega_i > 0$ since every edge $(i',j')$ in $C$ has length at least $-\omega_{i'}$. So, any such $C$ has positive length. If $C$ contains no edge $(i,j)$ with $m_{ij}= +\infty$, then
\[
l(C) = \sum_{(i,j)\in C}l_{ij} \geq \sum_{(i,j)\in C} (p_i - p_j) = 0. 
\]
If, in addition, \eqref{eq:lengthprice} is strict for each constrained edge, then this inequality is strict if $C$ contains a constrained edge.

\noindent \emph{($\Leftarrow$(i))}
Suppose that the blocking graph has no negative length cycles.
Define a path from $i$ to $j$  in the blocking graph as a sequence
$i_1, \dots, i_s$ with $i_1 = i$ and $i_s= j$. Like a cycle, its
length is $\sum_{t= 1}^{s-1} l_{i_ti_{t+1}}$. Since the blocking graph
does not have any negative length cycles, the length of the shortest
path from $i$ to $j$ is well defined. Fix $p_n = 0$ and for each $i\in
N$, let $p_i$ be the length of the shortest path from $i$ to
$n$. Then, for each pair $i,j\in N$, $l_{ij} + p_j$ is the length of
the shortest path from $i$ to $n$ with the first step through $j$. So,
by definition, the length of the shortest path from $i$ to $n$ does
not exceed this: $p_i \leq l_{ij} + p_j$.

\noindent \emph{($\Leftarrow$(ii))} Suppose that the blocking graph
contains no negative length cycles and that every cycle containing a
constrained edge has positive length. If there are no constrained
edges, then we are done by part (i). Otherwise,  let $\varepsilon$ be
the least length of a cycle containing a constrained edge. There are
finitely many cycles, so $\varepsilon > 0$.  We decrease the length of
every constrained edge: for each pair  $i,j\in N$, let
\[l_{ij}' =\left\{
\begin{array}{ll}
     l_{ij} - \frac{\varepsilon}{n+1}&\text{if }(i,j)\text{ is constrained} \\
     l_{ij}& \text{otherwise.}
\end{array}
\right.
\]Then, for any cycle $C$ that contains no constrained edges, $l'(C) =
l(C) \geq 0$. If $C$ contains a constrained edge, then, since $C$ has
at most $n$ edges, $l'(C) \geq l(C) - n\frac{\varepsilon}{n+1} \geq
\varepsilon - n\frac{\varepsilon}{n+1} > 0$. So no cycle has negative
length under $l'$. Proceeding with the argument of part (i) with $l'$
in place of $l$, we have $p \in \R^N$ such that, for each edge $(i,j)$, $l'_{ij} + p_j \geq p_i$. Then, for each edge $(i,j)$, $l_{ij} + p_j \geq l'_{ij} + p_j \geq p_i$, and for each constrained edge, $l_{ij} + p_j > l'_{ij} + p_j \geq p_i$.
\end{proof}

\begin{continuedexample}{ex:emptycore}
Consider the blocking graph of $x^*$, at which utilities are $(2,2,1)$. The compensations $m_{ij}$ and the lengths $l_{ij} = m_{ij} - 1$ are
\[
(m_{ij}) = \begin{pmatrix} 1 & 2 & 2\\ 0 & 2 & 2 \\ 0 & 1 & 1\end{pmatrix},
\qquad
(l_{ij}) = \begin{pmatrix} 0 & 1 & 1\\ -1 & 1 & 1 \\ -1 & 0 & 0\end{pmatrix}.
\]
The pair $(3,1)$ is constrained: agent 3 prefers item 1 with no money to her bundle. The pair $(2,1)$ is not: agent 2 consumes $(0,1)$. No other compensation is zero, so $(3,1)$ is the only constrained edge.

The cycles with one agent have lengths $0$, $1$ and $0$. The cycles
with two agents have lengths $l_{12} + l_{21} = 0$, $l_{13} + l_{31} =
0$ and $l_{23}+l_{32} = 1$. The cycles with three agents have lengths
$l_{12}+l_{23}+l_{31} = 1$ and $l_{13}+l_{32}+l_{21} = 0$. No cycle
has negative length, and no cycle contains only constrained edges. So
$x^*$ is in the weak core by \cref{lem:corecycle}(i). The cycle of
agents 1 and 3 has zero length and contains the constrained edge. So
$x^*$ is not in the strict core by \cref{lem:corecycle}(ii). 

The construction in the proof of \cref{lem:priceconstruction}(i) gives
the prices $p$. We fix $p_3 = 0$. The shortest path from agent 1 to
agent 3 is the edge $(1,3)$, of length 1. The shortest path from agent
2 to agent 3 passes through agent 1 and has length $l_{21} + l_{13} =
0$. So $p = (1,0,0)$, which is $p^*$.
\end{continuedexample}

We conclude the argument by using \cref{lem:equilibrium-star,lem:corecycle,lem:priceconstruction} to prove \cref{thm:weakequivalence,thm:strictequivalence}.

\begin{proof}[Proof of \cref{thm:weakequivalence}]
 By \cref{lem:equilibrium-star}(i) and \cref{lem:priceconstruction}(i), $x$ is a quasi-equilibrium allocation if and only if no $(i,i)$ is constrained and the blocking graph has no negative length cycles.\footnote{$(i,i)$ being constrained is not a property of $p$ but of $x$.}
By \cref{lem:corecycle}(i), $x$ is in the weak core if and only if the blocking graph has no negative length cycles and no cycle that contains only constrained edges.

Let $x$ be in the weak core. If $(i,i)$ is constrained, then $(i,i)$ is a constrained  edge, and forms a cycle containing only a constrained edge. So no $(i,i)$ is constrained, and $x$ is a quasi-equilibrium allocation.

Let $x$ be a quasi-equilibrium allocation and suppose that $\omega\in
\mathbb R^N_{++}$. Suppose that a cycle $C = (i_1, \dots, i_s)$ of the blocking graph contains only constrained edges. So $l(C) = l_{i_1i_2}  + \dots + l_{i_si_1} = -\sum_{t=1}^s \omega_{i_t} < 0$. This contradicts the absence of negative length cycles. So $x$ is in the weak core.
\end{proof}

\begin{proof}[Proof of \cref{thm:strictequivalence}]
By \cref{lem:equilibrium-star}(ii),  given $p\in \mathbb R^N$,
$(p,x)$ is a competitive equilibrium if and only if,   for each pair
$i,j\in N$, $(*ij)$ holds, strictly if $(i,j)$ is constrained. By \cref{lem:priceconstruction}(ii), such $p$ exists  if and only if the blocking graph has no negative length cycles and every cycle containing a constrained edge has positive length. Finally, by \cref{lem:corecycle}(ii), this cycle condition on the blocking graph holds if and only if $x$ is in the strict core.
\end{proof}

\begin{remark}\label{rem:tight}
The only role of strictly positive money endowments in proving
\cref{thm:weakequivalence} is to give cycles containing only constrained edges in the blocking graph negative length. The reasoning in the proof
follows as long as every cycle  (with  two or more agents on it) has
an agent with a positive money endowment. Since we have not modelled
restrictions on possible trading cycles, this would amount to at least
$n-1$ of the agents being endowed with positive amounts of
money. Without such a restriction, the set of quasi-equilibrium
allocations  may strictly include
the weak core, as discussed in \cref{fn:qeir}.
However, one could loosen the requirement by restricting the cycles along which agents could trade. Then, to ensure equivalence of the two sets, we would only need that at least one agent along any possible trading cycle of two or more agents   has positive endowment of  money.

The difference between the sets of weak core and quasi-equilibrium allocations is exactly the money-less cycles of trade, or barters. For each
$\omega\in\R^N_+$, the weak core is the set of quasi-equilibrium
allocations at which no cycle of two or more agents consists only of
constrained edges (\cref{prop:barterfree} in \cref{sec:nomoney}). The
agents of such a cycle would each gain by exchanging the items that
they are endowed with, without any money.
\end{remark}

The two theorems give
the result of \cite{quinzii1984ijgt} for economies in which budget
constraints do not bind on account of  her indispensability assumption.

\begin{corollary}[\citeauthor{quinzii1984ijgt}, \citeyear{quinzii1984ijgt}]\label{cor:quinzii}
Suppose that, for each pair $i,j\in N$, $u_i(\omega_i,i) \geq
u_i(0,j)$. Then no pair is constrained at an
individually rational allocation. So the weak core, the strict core
and the set of competitive equilibrium allocations coincide, and they
are nonempty. 
\end{corollary}
\begin{proof}
  Let $x\in A(N)$. If $x$ is individually rational, then by assumption, no pair $(i,j)$ is
  constrained. If $x$ is in the weak core, then it is individually rational, so its blocking graph has no constrained edge. By \cref{lem:corecycle}(i), it has no negative length cycle. So the condition of \cref{lem:corecycle}(ii) holds, and $x$ is in the strict core. The strict core is contained in the weak core, so the two coincide. By \cref{thm:strictequivalence}, they coincide with the set of competitive equilibrium allocations. The weak core is nonempty \citep{quinzii1984ijgt}.
\end{proof}

For quasi-linear utilities, the indispensability assumption is that
for each pair $i,j\in N$,  $\omega_i \geq v_{ij} -
v_{ii}$. Specifically, for the valuations of \cref{ex:emptycore} it
says that  $\omega_2 \geq 2$
and $\omega_3 \geq 2$.

\section{Efficient quasi-equilibria}\label{sec:eff}

An allocation $x \in A(N)$ \emph{Pareto dominates} another allocation
$x' \in A(N)$ if for each $i \in N$, $u_i(x_i) \geq u_i(x'_i)$ with at
least one strict inequality. The allocation $x$ is \emph{Pareto
  efficient} if it is not Pareto dominated by any other allocation. Of
course, any strict core, or competitive equilibrium,  allocation is Pareto efficient as $N$ would
otherwise block it. However, a
weak core allocation, and hence a quasi-equilibrium allocation, may
not be efficient. In \cref{ex:emptycore}, the allocation without trade
is a quasi-equilibrium allocation and is Pareto dominated by
$x^*$. 

Despite this, the prices at a quasi-equilibrium are ``correct'' in the
sense that the inefficiency can always be fixed by trade at those
prices. 
Let $(p,x)$ be a quasi-equilibrium with $x = (m,\sigma)$. A \emph{fixed-price improving cycle} at $(p,x)$ is a list of $s$ distinct agents $i_1,\dots,i_s$ such that, for each $t = 1,\dots,s$, with $i_{s+1} = i_1$,
\[
p_{\sigma(i_{t+1})} \leq \omega_{i_t} + p_{i_t}
\quad\text{and}\quad
u_{i_t}(\omega_{i_t}+p_{i_t}-p_{\sigma(i_{t+1})},\, \sigma(i_{t+1})) \geq u_{i_t}(x_{i_t}),
\]
with the second inequality strict for at least one $t$. So each agent
of the cycle demands the item assigned to the next at the same
quasi-equilibrium prices. We \emph{execute} the cycle by giving, for
each $t=1,\dots, s,$ $i_t$ the bundle
$(\omega_{i_t}+p_{i_t}-p_{\sigma(i_{t+1})},\, \sigma(i_{t+1}))$ and
leaving the bundles of the other agents unchanged. One way to think
about such an improving cycle is this: the market determines an
allocation of trades, but before each agent actually
executes their designated trade, a  clearing house could
coordinate swaps of these trades. 

A quasi-equilibrium is \emph{trade-proof} if there is no fixed-price improving cycle at it. Each competitive equilibrium is trade-proof, since an agent who gains in the cycle finds a better bundle in her budget set.

\begin{theorem}\label{thm:eff}
Let $(p,x)$ be a quasi-equilibrium. The allocation $x$ is Pareto efficient if and only if $(p,x)$ is trade-proof.
\end{theorem}

The proof is in \cref{sec:effproofs}. The main step is  \cref{lem:efficiency}: an allocation that Pareto dominates a quasi-equilibrium allocation is supported by the same prices, and the agents who gain are rationed at the quasi-equilibrium.

\begin{continuedexample}{ex:emptycore}
At the quasi-equilibrium of $p^* = (1,0,0)$ and the allocation without
trade, agents 1 and 2 form a fixed-price improving cycle. Agent 1
receives $(2,2)$ and is indifferent. Agent 2 receives $(0,1)$ and
gains. Executing the cycle gives $x^*$, which is efficient and $(p^*,x^*)$
is trade-proof. 
\end{continuedexample}

We conclude this section by observing that an efficient quasi-equilibrium always exists.  \cref{thm:eff} gives 
a clear explanation of how  efficiency fails for quasi-equilibria, and
how we can get to the efficient frontier: via re-trading at the same
prices.
The resultant allocation is again a quasi-equilibrium at the same
prices (\cref{lem:efficiency}), and it Pareto dominates the previous
one. Given fixed prices, an assignment determines the entire allocation, so  no assignment recurs. Since there are finitely many
assignments, we reach an efficient quasi-equilibrium after finitely
many iterations. Since the weak core is nonempty for any $\omega\in
 \mathbb R_+^N$, \cref{thm:weakequivalence} and the argument above
 ensure that an efficient quasi-equilibrium exists as well.

 \section{A second welfare theorem}\label{sec:swt}
So far, we have shown that a Pareto efficient quasi-equilibrium always
exists. In the next section, we will show that an arbitrarily small
redistribution of the money endowment turns such a quasi-equilibrium
into a competitive equilibrium. The main tool to prove this is
\cref{lem:swt} below, but it also delivers a result of 
independent interest in the form of a  second welfare theorem.  A
Pareto efficient allocation is a competitive equilibrium allocation
after suitable transfers of money. No item is transferred and each
agent still owns the item that she is endowed with.
Given an economy $(\omega, u)$, for $t \in \R^N$ with $\sum_{i \in N}t_i = 0$, a \emph{competitive
  equilibrium with transfers $t$ at $(\omega, u)$} is a competitive equilibrium at $(\omega,u)$ as
defined in \cref{sec:model} with $\omega_i + t_i$ in place of
$\omega_i$ in the budget set of each $i\in N$.\footnote{We allow
  $\omega_i + t_i < 0$. An agent who is taxed more than her money
  endowment  pays the difference out of the proceeds from her item.}

\cref{lem:swt} is the counterpart of the separation step in the proof of
the second welfare theorem for exchange economies with convex
preferences. There, the aggregate bundles that can be divided so that
each agent is at least as well off as at a given Pareto efficient
allocation form a convex set, and a hyperplane separates this set from
the aggregate endowment. Its normal is the supporting price vector.
Here, fix a Pareto efficient allocation $x = (m,\sigma)$ where each
compensation is finite. If the items
were instead assigned by $\sigma'$, the least total amount of money
that would  make 
each agent at least as well off as at $x$ is
$\sum_{i\in N} m_{i\sigma'(i)}$. Since $x$ is efficient, for each $\sigma'$, this is at
least $\sum_{i\in N}\omega_i$, and it equals
$\sum_{i\in N}\omega_i$ for $\sigma' = \sigma$. So $\sigma$ minimizes
$\sum_{i\in N} m_{i\sigma'(i)}$ over all assignments $\sigma'$.
The set of assignments is not convex, but we may consider a
convexified version where each agent receives
\emph{shares} of the items that add up to one. A \emph{fractional
assignment} is then a bistochastic matrix and for each item, the shares
of it that the agents receive also add up to one. Let the cost of a
fractional assignment be linear so that  each unit of item $j$ that agent $i$
receives costs $m_{ij}$. By the Birkhoff--von Neumann theorem, each
fractional assignment is a weighted average of assignments, and so its
cost is the same weighted average of their costs. The least cost
over fractional assignments is attained at an assignment, and $\sigma$
solves the convexified problem as well. This problem is a linear
programme, and the variables of its dual are the supporting prices and
incomes.

The proof follows this structure, with special care for two things.
First, we exclude the pairs with infinite compensation. If
$m_{ij} = +\infty$, there is no Pareto improvement from $x$ that
assigns $j$ to $i$. Second, the dual gives only weak inequalities,
while we need strict inequalities for constrained pairs. So we lower
the cost of each constrained pair slightly. Since $x$ is efficient,
$\sigma$ remains a solution despite these modifications to the
cost minimization problem.

\begin{lemma}\label{lem:swt}
Let $x = (m, \sigma)$ be a Pareto efficient allocation. There are
$p \in \R^N$ and $t \in \R^N$ such that
\begin{enumerate}[label=(\roman*), itemsep=0pt, topsep=2pt]
  \item for each
        $(i,j) \in N\times N$,  $(\omega_i + t_i + p_i) - p_j \leq m_{ij}$,
  \item  for each constrained
        $(i,j) \in N\times N$,
  $(\omega_i + t_i + p_i) - p_j < m_{ij}$, and
  \item for each $i \in N$, $m_i + p_{\sigma(i)} = \omega_i + t_i + p_i$.
\end{enumerate}
(Since $x$ is efficient, $\sum_{i \in N} m_i = \sum_{i \in N} \omega_i$.
So Condition (iii) implies that $\sum_{i \in N} t_i = 0$.)
\end{lemma}

\begin{proof}
A pair $(i,j)$ is \emph{finite} if $m_{ij} < +\infty$, and
 an assignment $\sigma'$ is finite if, for each $i\in N$, $(i,\sigma'(i))$ is finite.
Each constrained pair is finite. By \cref{obs:compensations}, for each $i\in N$,
$m_{i\sigma(i)} = m_i$.
So $\sigma$ is finite, and no pair $(i,\sigma(i))$ is constrained.

For each finite assignment $\sigma'$, let
\[
  \delta(\sigma') = \sum_{i \in N} m_{i\sigma'(i)} - \sum_{i \in N} \omega_i .
\]
Then $\delta(\sigma) = 0$. There is no finite $\sigma'$ with
$\delta(\sigma') < 0$, as
$\bigl(( m_{i\sigma'(i)} - \tfrac{\delta(\sigma')}{n} )_{i\in N},\ \sigma'\bigr)$
would be an allocation that Pareto dominates $x$. Moreover, if
$\delta(\sigma') = 0$, there is no $i \in N$ such that
$(i, \sigma'(i))$ is constrained, since
$\bigl( (m_{i\sigma'(i)})_{i\in N}, \sigma' \bigr)$ would otherwise be
an allocation that Pareto dominates $x$.
If there is a finite $\sigma'$ such that $\delta(\sigma') > 0$, let
$\varepsilon$ be the least positive value of $\delta$ over the finite
assignments. Otherwise, let $\varepsilon = 1$.

We now use $\varepsilon$ to define costs such that $\sigma$ gives a cost
minimizing fractional assignment.  To handle pairs that are not
finite, let $L$ be a large number such that
\[
  L > \varepsilon + \sum_{i\in N}\omega_i.
\]
For each pair
$(i,j)$, let
\[
  c_{ij} =
  \begin{cases}
     - \dfrac{\varepsilon}{n+1} & \text{if $(i,j)$ is constrained,} \\[1.5ex]
    m_{ij} & \text{if $(i,j)$ is finite but not constrained,}\\[1.5ex]
    L & \text{if $(i,j)$ is not finite.}\\[1.5ex]
  \end{cases}
\]
For each constrained pair $(i,j)$, $m_{ij} = 0$. So for each finite
pair $(i,j)$, $c_{ij}\leq m_{ij}$, with strict inequality if the pair is constrained.

We show that $\sigma$ minimizes $\sum_{i\in N} c_{i\sigma'(i)}$ over
all assignments $\sigma'$, and that the least value is
$\sum_{i\in N}\omega_i$. Since no pair $(i,\sigma(i))$ is constrained and each is finite, $\sum_{i\in N} c_{i\sigma(i)} = \sum_{i\in N} m_i = \sum_{i\in N}\omega_i$.
Consider any other $\sigma'$. Since there is no $\sigma'$ with $\delta(\sigma') < 0$, there are three cases:
\begin{itemize}
\item

If $\sigma'$ is not finite, then there 
is $i\in N$ with $m_{i\sigma'(i)} = +\infty$ and $c_{i\sigma'(i)}
=L$.
Then each other pair $(j,\sigma'(j))$ has
$c_{j\sigma'(j)}\geq -\tfrac{\varepsilon}{n+1}$, so
$\sum_{i\in N}c_{i\sigma'(i)} \geq L - \tfrac{(n-1)\varepsilon}{n+1}$,
which exceeds $\sum_{i\in N}\omega_i$ by our choice of $L$.
\item
If  $\sigma'$ is finite and $\delta(\sigma') = 0$, then as noted
above, no   pair $(i,\sigma'(i))$ is constrained. So
  $\sum_{i\in N} c_{i\sigma'(i)} = \sum_{i\in N} m_{i\sigma'(i)}
  = \sum_{i\in N}\omega_i$.

\item If  $\sigma'$ is finite and $\delta(\sigma') > 0$, then
  $\delta(\sigma')\geq\varepsilon$. There are no more than $n$
  constrained pairs 
  $(i,\sigma'(i))$, so
  $\sum_{i\in N} c_{i\sigma'(i)} \geq \sum_{i\in N}\omega_i
  + \varepsilon - \tfrac{n\varepsilon}{n+1} > \sum_{i\in N}\omega_i$.
\end{itemize}

Now consider the relaxed problem of choosing a fractional assignment
$(y_{ij})_{i,j\in N}$ to minimize
$\sum_{i,j\in N} c_{ij}\,y_{ij}$.
By a standard fact, this linear programme has an integral
solution, which is an assignment.
Its value is $\sum_{i\in N}\omega_i$ as achieved by $\sigma$. The dual
of this linear programme  chooses $a,b\in\R^N$ to maximize
$\sum_{i\in N} a_i + \sum_{j\in N} b_j$ subject to
the constraint that, for each pair $i,j\in N$, $a_i + b_j\leq
c_{ij}$. By the duality 
theorem, the two problems have the same value.
So there are $a,b\in\R^N$ such that
\begin{enumerate}
  \item[(a)]  for each $(i,j)\in N\times N$, $a_i + b_j \leq c_{ij}$ and
  \item[(b)] $\sum_{i\in N} a_i + \sum_{j\in N} b_j = \sum_{i\in N}\omega_i$.
\end{enumerate}
Since $\sum_{i\in N} c_{i\sigma(i)} = \sum_{i\in N}\omega_i$ and
for each $i\in N$, $a_i + b_{\sigma(i)}\leq c_{i\sigma(i)}$,  (b) implies that
\begin{equation}\label{eq:slack}
  \text{for each $i\in N$,} \quad a_i + b_{\sigma(i)} = c_{i\sigma(i)} = m_i.
\end{equation}
For each $i\in N$, let
\[
  p_i = - b_i
  \qquad\text{and}\qquad
  t_i = a_i  - \omega_i - p_i .
\]
Then for each $(i,j)\in N\times N$,
\[
  (\omega_i + t_i + p_i) - p_j = a_i + b_j .
\]
So, by (a), for each finite pair $(i,j)$,
$(\omega_i + t_i + p_i) - p_j \leq c_{ij}$. Since $c_{ij}\leq m_{ij}$,
with strict inequality if $(i,j)$ is constrained, Conditions (i) and (ii)
are true for the finite pairs. Condition (i) is true for any other pair
because $m_{ij} = +\infty$, and no such pair is constrained. Condition (iii)  is \cref{eq:slack}.
\end{proof}

\begin{theorem}\label{thm:swt}
An allocation $x \in A(N)$ is Pareto efficient if and only if there
are a profile of transfers $t \in \R^N$ such that  $\sum_{i \in N} t_i
= 0$ and a price vector $p \in \R^N$ such that $(p,x)$ is a
competitive equilibrium with transfers  $t$.
\end{theorem}
\begin{proof}
\noindent \emph{($\Leftarrow$)} Suppose that $(p,x)$ is a competitive
equilibrium with transfers $t$, where $x = (m,\sigma)$,
and that $x' = (m',\sigma')\in A(N)$ Pareto dominates $x$. Let
$i \in N$. If $u_i(x'_i) > u_i(x_i)$, then $i$ cannot afford $x'_i$,
so $m'_i + p_{\sigma'(i)} > \omega_i + t_i + p_i$. If $u_i(x'_i) =
u_i(x_i)$, then $m'_i + p_{\sigma'(i)} \geq \omega_i + t_i + p_i$,
since otherwise she could afford $(m'_i + \varepsilon, \sigma'(i))$
for some $\varepsilon > 0$, which she prefers to $x_i$. Summing over
$i \in N$, with at least one strict inequality, and using that
$\sigma'$ is a permutation and $\sum_{i\in N} t_i = 0$, we have
$\sum_{i \in N} m'_i > \sum_{i\in N}\omega_i$. This contradicts 
$x'\in A(N)$. 

\medskip
\noindent \emph{($\Rightarrow$)} Suppose $x = (m,\sigma)$ is efficient. Let $p$ and $t$ be as stated in \cref{lem:swt}.
By \cref{lem:swt}(iii), for each $i\in N$, $m_i + p_{\sigma(i)} =
\omega_i + t_i + p_i$, so $i$ can afford $x_i$. Let $i,j\in N$ and $m'_i \geq 0$ be such that $u_i(m'_i,j) > u_i(x_i)$.
By \cref{obs:compensations}, $m'_i \geq m_{ij}$. If $(i,j)$ is constrained, then by \cref{lem:swt}(ii), $m'_i + p_j \geq m_{ij} + p_j > \omega_i + t_i + p_i$. If $(i,j)$ is not constrained, then $m'_i > m_{ij}$ by \cref{obs:compensations}, so by  \cref{lem:swt}(i), $m'_i +p_j> m_{ij} + p_j \geq \omega_i + t_i + p_i$. In both cases $i$ cannot afford $(m'_i,j)$.
\end{proof}

\cref{thm:swt} covers efficient allocations at which some agent  consumes an item that no amount of money with another item would compensate her for. The compensations for such pairs are infinite and impose no restriction on the prices.
It also covers efficient allocations where there are some constrained pairs. \cite{svensson1983ecta} proves the ``only if'' direction, with
incomes in place of transfers, for efficient allocations at which
each compensation is finite and positive, so that no pair is
constrained.

\begin{continuedexample}{ex:emptycore}
Consider the efficient allocation at which agent 1 receives $(1.5,
2)$, agent 2 receives $(0,1)$, and agent 3 receives $(1.5, 3)$. It is
a competitive equilibrium allocation with the
transfers   $t = (-1.5, 1, 0.5)$ at the prices $(2,0,0)$. Agent 1's endowment of money after the transfer is $-0.5$. She pays the transfer out of the proceeds from selling her item.\footnote{This is unavoidable here: the price of item 1 has to exceed that of item 3 by more than $1.5$ to keep agent 3 from buying it, and items 2 and 3 have the same price.}
\end{continuedexample}

\section{Generic existence}\label{sec:generic}
We are now ready to consider our main question: how common is it that
there is no competitive equilibrium?

Given a profile of utility functions $u$, let
\[
\mathcal E^u = \{\omega\in \mathbb R_+^N \,|\, \text{ a competitive equilibrium exists at }(\omega,u)\}
\]
be the set of endowments at which a competitive equilibrium
exists. Let $\mathcal F^u = \R^N_{++}\setminus \mathcal E^u$ be the
set of profiles of positive endowments at which none exists. The question is how large $\mathcal F^u$ is.

\subsection{Density}
In the last section, we showed that an arbitrary Pareto efficient
allocation can be supported as a competitive equilibrium with
transfers. Though the transfers could be large, for a Pareto
efficient quasi-equilibrium allocation, 
arbitrarily small transfers will do. This is the step that leads to the
generic existence results that follow.

\begin{lemma}\label{lem:smalltransfers}
  
Consider an economy $(\omega, u)$ such that $\omega \in \R_{++}^N$. If $x$ is an efficient
quasi-equilibrium allocation at $(\omega, u)$, there are $\overline
\alpha \in (0,1)$ 
and $t \in \R^N$ such that $\sum_{i\in N}t_i = 0$, and for each  $\alpha
\in (0,\overline \alpha)$,
\begin{enumerate}[label=(\roman*), itemsep=0pt, topsep=2pt]
    \item $\omega + \alpha t \in \R^N_{++}$ and
    \item there
is $p^\alpha \in \R^N$ such that $(p^\alpha,x)$ is a competitive
equilibrium at $(\omega+\alpha t, u)$.
\end{enumerate}  
\end{lemma}
\begin{proof}
Let $(p,x)$ be an  efficient quasi-equilibrium with $x =
(m,\sigma)$. Let $t \in \R^N$ and $p'\in \mathbb R^N$ be as in
\cref{lem:swt}, so that $\sum_{i \in N} t_i =0$. For each $\alpha \in
[0,1]$, let $p^\alpha = (1-\alpha)p + \alpha p'$ and $\omega^\alpha =
\omega+\alpha t$. Since $\omega \in \R_{++}^N$, there is $\overline
\alpha \in (0,1)$ such that, for each $i \in N$, $\omega_i +
  \overline\alpha t_i \geq 0$. Then, for each $\alpha \in (0,
  \overline \alpha)$, $\omega^\alpha \in \R^N_{++}$. Fix such
$\alpha$. 

Since $(p,x)$ is a quasi-equilibrium, each agent spends her income. With \cref{lem:swt}(iii), for each $i \in N$,
\[
\begin{array}{l}
m_i + p_{\sigma(i)} = \omega_i+p_i,  \\
m_i + p'_{\sigma(i)} = \omega_i+t_i+p'_i.
\end{array}
\]
Multiplying the first line by $1-\alpha$ and the second by $\alpha$ and adding, $m_i + p^\alpha_{\sigma(i)} = \omega^\alpha_i+p^\alpha_i$.

Let $i,j \in N$ with $m_{ij} < +\infty$. By \cref{lem:equilibrium-star}(i), $m_{ij}+ p_j \geq \omega_i+p_i$. By \cref{lem:swt}(i), $m_{ij}+ p'_j \geq \omega_i+t_i+p'_i$, and by \cref{lem:swt}(ii) this inequality is strict if $(i,j)$ is constrained. Since $\alpha > 0$, taking the same combination gives $m_{ij} + p^\alpha_j \geq \omega^\alpha_i+p^\alpha_i$, with strict inequality if $(i,j)$ is constrained.

The compensations and the constrained pairs at $x$ do not depend on
the endowments. Since $\sum_{i\in N}\omega^\alpha_i = \sum_{i \in
  N}\omega_i$, $x$ is an allocation of the economy with endowments
$\omega^\alpha$. So, by \cref{lem:equilibrium-star}(ii) applied to the
economy $(\omega^\alpha,u)$, $(p^\alpha,x)$ is a competitive
equilibrium at $(\omega^\alpha,u)$.
\end{proof}

\begin{continuedexample}{ex:emptycore}
The allocation $x^*$ is an efficient quasi-equilibrium allocation. Let
$t = (-1, 1, 0)$. For each $\alpha \in (0,1)$, $x^*$ is a competitive
equilibrium allocation with money endowments $\omega + \alpha t =
(1-\alpha, 1+\alpha, 1)$, at the prices $(1+\alpha, 0, 0)$. Agent 2
can now pay a price for item 1 that agent 3 cannot. 
\end{continuedexample}

\begin{theorem}\label{thm:densexist}
For each economy $(\omega, u)$ and each  $\varepsilon > 0$, there is
$\hat\omega\in \mathcal E^u\cap \mathbb R^N_{++}$ such that, for each
$i\in N$, $|\omega_i - \hat \omega_i| < \varepsilon$.  So $\mathcal
E^u$ is dense in $\mathbb R^N_{+}$ and  $\mathcal F^u$ has
    empty interior. 
\end{theorem}
\begin{proof}
  Consider  $(\omega, u)$ and  $\varepsilon > 0$. 
  Let  $\omega' = \omega$ if $\omega\in   \R^N_{++}$ and otherwise, for each $i\in N$, let  $\omega'_i = \omega_i + \frac{\varepsilon}{4}$.
As shown in
  \cref{sec:eff}, there is a Pareto efficient quasi-equilibrium
   $(p,x)$ of the economy $(\omega', u)$.  By
  \cref{lem:smalltransfers}, there are $\overline\alpha > 0$ and $t\in
  \mathbb R^N$ such that for each $\alpha \in (0, \overline \alpha)$,
  $\omega' + \alpha t \in \R^N_{++}$ and $x$ is a competitive
  equilibrium allocation at $(\omega'+ \alpha t,u)$. Take
   $\alpha\in(0,\overline \alpha)$ such that, for each $i\in N$, $\alpha |t_i| < \frac\varepsilon 2$, and set $\hat \omega = \omega' + \alpha t$. Then $\hat\omega
  \in \mathcal E^u\cap\R^N_{++}$ and, for each $i\in N$,  $|\omega_i -
  \hat\omega_i| <  \varepsilon$. Thus,  $\mathcal
  E^u$ is dense in  $\mathbb  R^N_{+}$.

  Suppose that $\mathcal F^u$ contained a nonempty open subset $U$ of
  $\R^N$. Let $\omega \in U$ and let $\varepsilon > 0$ be such that
  $U$ contains each $\hat\omega$ such that, for each $i \in N$, $|\omega_i - \hat\omega_i| <
  \varepsilon$. By the above, there is such $\hat
  \omega$ in $\mathcal E^u$, a contradiction. So $\mathcal F^u$ has empty interior.
\end{proof}

Density is all that we can show without further assumptions on
utilities. While a dense set may have a complement of positive
measure, we show under additional assumptions on utilities,  this does not happen.

\subsection{Quasi-linear utilities}
We first take utilities to be quasi-linear.  Viewing ours  as a
partial equilibrium analysis,  money stands for all
other goods, and an 
agent's valuation of it is linear, but she cannot spend more than she
has: a firm may face a liquidity constraint, and an agent who buys on
behalf of a principal may face a spending cap. Quasi-linearity is not
what makes budget constraints matter. None of the results so far uses
it, and the constraint is itself an extreme income effect. For quasi-linear utilities, we are able to state our strongest form of  generic
existence. We consider a broader class of utilities in the next subsection.

We represent a profile of quasi-linear utility functions by its
valuations $v\in \mathbb R^{N\times N}$ and write $\mathcal E^v$ and $\mathcal F^v$ for the corresponding sets of endowments. A \emph{hyperplane} in $\R^k$ is a set of the form $\{z \in \R^k \,|\, a\cdot z = b\}$ with $a \in \R^k\setminus\{0\}$ and $b \in \R$. A finite union of hyperplanes has Lebesgue measure zero and is nowhere dense.

\begin{theorem}\label{thm:hyperplanes}
    For each $v\in \mathbb R^{N\times N}$, $\mathcal F^v$ is contained in the union of finitely many hyperplanes in $\mathbb{R}^N$. The set of quasi-linear economies without a competitive equilibrium, $\mathcal F = \{(v,\omega)\,|\,v\in \mathbb R^{N\times N}, \omega\in \mathcal F^v\}$, is contained in the union of finitely many hyperplanes in $\mathbb R^{N\times N}\times \mathbb R^N$.
\end{theorem}
\begin{proof}
A subset of $\R^k$ is \emph{semilinear} if it is a finite union of  the sets  of
solutions to finitely many linear inequalities, some strict and some
weak. A semilinear set  is made of  convex pieces. We use two facts about such sets. First, the projection
of a semilinear  set onto some of its coordinates is  also
semilinear (quantifier elimination). Second, the complement of a  semilinear set  is
a semilinear   set (De Morgan's Law).  We proceed in three steps:

\noindent \emph{Step 1.} For each assignment $\sigma$ and each
$D\subseteq N\times N$, consider the semilinear set $K(\sigma, D)$ described by the following linear inequalities in $(v,\omega,p)$:
\[
\begin{array}{ll}
     \text{for each }i\in N& \omega_i > 0,\text{ and } p_{\sigma(i)} \leq \omega_i + p_i,   \\
     \text{for each }(i,j)\in D & p_j > \omega_i + p_i,\\
     \text{for each }(i,j)\in (N\times N)\setminus D &
     p_j \leq \omega_i + p_i \text{ and }v_{i\sigma(i)} -p_{\sigma(i)} \geq v_{ij}-p_j.
\end{array}
\]
Here $D$ is the set of pairs $(i,j)$ such that $i$ cannot afford any bundle with item $j$. For the other pairs, the last inequality says that the bundle with item $j$ that exhausts the income of $i$ is not better for her than the one with item $\sigma(i)$.

Let $(v, \omega)\in \mathbb R^{N\times N}\times \mathbb R^N_{++}$, let
$p\in \mathbb R^N$ and let $\sigma$ be an assignment. For each
  $i \in N$, define $m_i =\omega_i + p_i - p_{\sigma(i)}$, and let $D
= \{(i,j)\in N\times N\,|\, p_j > \omega_i + p_i\}$. Then
$(p,(m,\sigma))$ is a competitive equilibrium of the economy
$(v,\omega)$ if and only if $(v,\omega,p)\in K(\sigma, D)$. Indeed,
$m_i \geq 0$ if and only if $p_{\sigma(i)}\leq \omega_i + p_i$, and
then $(m,\sigma)$ is an allocation at which each agent spends her
income. Agent $i$ can afford a bundle with item $j$ if and only if
$(i,j)\notin D$. Among the bundles with item $j$ that she can afford,
the best is $(\omega_i + p_i - p_j, j)$. It is not better than
$(m_i,\sigma(i))$ if and only if $v_{ij} + \omega_i + p_i - p_j \leq
v_{i\sigma(i)} + \omega_i + p_i - p_{\sigma(i)}$. Moreover, in each
competitive equilibrium each agent spends her income, so each
competitive equilibrium is of this form. 

For fixed $v\in \mathbb R^{N\times N}$, let $K_\omega(\sigma, D;v)$ be
the set of $\omega$ such that $(v,\omega,p) \in K(\sigma,D)$ for some
$p$. Let $K_{v,\omega}(\sigma,D)$ be the set of $(v,\omega)$ such that
$(v,\omega,p) \in K(\sigma,D)$ for some $p$. These are projections of
semilinear sets, so they are semilinear.

\noindent \emph{Step 2.} By Step 1,
\[
\mathcal E^v \cap \R^N_{++} = \bigcup_{\sigma, D}K_\omega(\sigma,D;v),
\]
a semilinear set. So $\mathcal F^v$, which is the intersection of $\R^N_{++}$ with the complement of this set, is a  semilinear set.

\noindent \emph{Step 3.} By \cref{thm:densexist}, $\mathcal F^v$ has
empty interior. Since it is semilinear, it is a finite union of convex
sets, each of which has empty interior. A convex subset of $\R^N$ with
empty interior is contained in a hyperplane. So $\mathcal F^v$ is
contained in the union of finitely many hyperplanes.

\medskip
We conclude by showing that $\mathcal F$ too is contained in finitely many hyperplanes and thus has zero measure. The set of quasi-linear economies in $\R^{N\times N}\times\R^N_{++}$ at which a competitive equilibrium  exists is
$
\bigcup_{\sigma, D} K_{v,\omega}(\sigma, D).
$
As in Step 2, its complement $\mathcal F$ in $\mathbb R^{N\times
  N}\times \mathbb R^N_{++}$ is a finite union of semilinear sets. It has empty interior: if it contained an open set, then for some $v$, $\mathcal F^v$ would contain an open set, contradicting \cref{thm:densexist}. As in Step 3, $\mathcal F$ is contained in the union of finitely many hyperplanes in $\mathbb R^{N\times N}\times \mathbb R^N.$
\end{proof}

\begin{continuedexample}{ex:emptycore}
Keep the valuations as before and let $\omega \in \R^3_+$. Then
\[
\mathcal F^v = \{\omega \in \R^3_{++}\,|\, 1 \leq \omega_2 = \omega_3 < 2\},
\]
which is contained in the hyperplane $\omega_2 = \omega_3$. To see
this, let $(p,(m,\sigma))$ be a competitive equilibrium. As in the
argument for $\omega = (1,1,1)$, the two agents who consume items 2
and 3 each value them equally and can afford the cheaper of the two,
so $p_2 = p_3$. We can normalize prices so that $p_2 = p_3 = 0$,
leaving only $p_1$ free. An agent $i \in \{2,3\}$ who does
not consume item 1 has utility $\omega_i$. She does not prefer a bundle
with item 1 that she can afford if and only if $p_1 > \omega_i$ or $p_1
\geq 2$. 

If $\sigma(1) = 1$, agent 1's utility is  $1 + \omega_1$, and item 2 would leave her $\omega_1 + p_1$. So $p_1 \leq 1$, and $p_1 > \omega_i$ for $i = 2, 3$. Such $p_1$ exists if and only if $\omega_2 < 1$ and $\omega_3 < 1$.

If $\sigma(2) = 1$, agent 2 can afford item 1 and does not prefer her
own item if and only if $p_1 \leq \omega_2$ and $p_1 \leq 2$. Agent 1
does not prefer her own item if and only if $p_1 \geq 1$. Agent 3
 demands only item 1 unless $p_1 > \omega_3$ or $p_1 \geq 2$. Such
$p_1$ exists if and 
only if $\omega_2 \geq 2$, or $\omega_2 \geq 1$ and $\omega_2 >
\omega_3$. The case $\sigma(3) = 1$ is symmetric. 

So no competitive equilibrium exists if and only if
$\max\{\omega_2,\omega_3\}\geq 1$ and neither of the last two cases
applies, which is the case if and only if $1 \leq \omega_2 = \omega_3
< 2$. 
\end{continuedexample}

The proof of the first part of \cref{thm:hyperplanes} generalizes
beyond quasi-linear utilities. Suppose that each $u_i(\cdot,j)$ is piecewise
linear in money with finitely many pieces. For a given assignment and
a given set $D$, specify in addition, for each agent and each item
that she can afford, the pair of consecutive kinks between which the
amount of money that she would have with that item lies. Then the
conditions for a competitive equilibrium are again finitely many
linear inequalities in $(\omega,p)$, and Steps 1 to 3 apply. So
$\mathcal F^u$ is contained in the union of finitely many
hyperplanes. 

\subsection{Definable utilities}\label{sec:definable}

Piecewise linear utilities are as far as linear inequalities take us.
If utilities are curved in money, the conditions for a competitive
equilibrium are not linear, and the sets corresponding to those  in the proof of
\cref{thm:hyperplanes} are not semilinear. But that proof uses only
three properties of semilinear sets. A projection of a semilinear set
is semilinear. Finite unions and complements of semilinear sets are
semilinear. A semilinear set with empty interior is nowhere dense
and has Lebesgue measure zero. Larger families of sets have the same
properties, and the proof applies to utilities for which the
conditions for a competitive equilibrium describe sets in such a
family. We introduce these families in three steps: sets described by
polynomial inequalities, then the general notion of a family with the
first two properties, and then the condition that gives the
third.\footnote{These notions  have been used in
economics to obtain generic properties of equilibria without
differentiability
\citep{blumezame1992,richterwong2000jme,kubler2007ecta}.}

A subset of $\R^k$ is \emph{semialgebraic} if it is a finite union of
sets each of which is defined by finitely many polynomial equalities
and inequalities. Each semilinear set is semialgebraic: its
polynomials have degree one. Finite unions and complements of
semialgebraic sets are semialgebraic. So are their projections (the
Tarski--Seidenberg theorem). 
The semilinear sets and the semialgebraic sets are two instances of
the following notion, which generalizes families of sets for which
these properties hold. A \emph{structure} is a sequence $\mathcal S = (\mathcal S_k)_{k \geq 1}$, where each $\mathcal S_k$ is a family of subsets of $\R^k$, such that for each $k \geq 1$:
\begin{enumerate}[itemsep=0pt, topsep=2pt]
\item $\mathcal S_k$ is a Boolean algebra.\footnote{It contains $\R^k$ and is closed under finite unions and complements.}
\item If $A \in \mathcal S_k$, then $\R \times A$ and $A \times \R$ are in $\mathcal S_{k+1}$.
\item $\{(x_1,\dots,x_k) \in \R^k \,|\, x_1 = x_k\} \in \mathcal S_k$.
\item If $A \in \mathcal S_{k+1}$, then the projection of $A$ onto its first $k$ coordinates is in $\mathcal S_k$.
\end{enumerate}
The structure is \emph{o-minimal} if the following hold as
well:\footnote{We refer the unfamiliar reader to \cite{steinhorn2008}
  for  an introduction written for economists, which we found
  immensely helpful. For full treatment of the results that we use,
  see \cite{vandendries1998}.}
\begin{enumerate}[start=5, itemsep=0pt, topsep=2pt]
\item $\{(x,y) \in \R^2 \,|\, x < y\} \in \mathcal S_2$; and
\item the sets in $\mathcal S_1$ are exactly the finite unions of points and intervals.
\end{enumerate}

There are o-minimal structures much larger than the semialgebraic
sets. Consider the smallest structure that contains the semialgebraic
sets and the graph of the exponential function. It is o-minimal
\citep{wilkie1996jams}.\footnote{More generally, the real field with
  the exponential function and all ``restricted analytic functions'' is
  o-minimal \citep{vddmm1994annals}. } It contains the graphs of the logarithm and of the
power functions for real exponents as well.

Once we have fixed  an o-minimal structure that contains the semialgebraic sets, a set is \emph{definable} 
if it belongs to the structure, and a function is definable if its
graph is. Given the structure containing the exponential function,
which we have described above, a wide range of continuous utility
functions, each strictly increasing over $m\geq 0$, is
definable. For instance, we could have $u_i(m,j) = v_{ij} +
f_{ij}(m)$ where $f_{ij}(m)$ is, for some $a> 0$, $m^a$ , $\log(a+m)$,
or $-e^{-am}$, in addition to piecewise linear or
polynomial. Essentially, any utilities that are defined by formulas
involving polynomials, exponents, or logs are definable.\footnote{What are not definable in the chosen o-minimal structure are utilities that oscillate infinitely often, like
  $f_{ij}(m) = m + \sin(m)$.}

We use the following facts about definable sets. They correspond to the 
properties of semilinear sets that we used in the proof of \cref{thm:hyperplanes}.
\begin{enumerate}[label=(D\arabic*), itemsep=2pt, topsep=2pt]
\item A set in $\R^k$ described by a first order
  formula involving finitely many quantified variables and definable sets, and a finite string of negations, conjunctions, and disjunctions
  is a definable set. 
\item  A definable set $A \subseteq \R^k$, with empty interior is
  nowhere dense and has Lebesgue measure zero.\footnote{This is given by Theorem D of \cite{fornasieroetal2017aim}.
It applies in each o-minimal structure, where every definable set is a
Boolean combination of open definable sets.}
\end{enumerate}

With these facts about definable sets, we extend the first part
of \cref{thm:hyperplanes} to cover definable utilities.

\begin{thmsixstar}\phantomsection\label{thm:definable}
Suppose that, for each $i,j \in N$, the function $u_i(\cdot,j)$ is definable. Then $\mathcal F^u$ is definable. So it is nowhere dense and has Lebesgue measure zero.
\end{thmsixstar}
\begin{proof}
We follow the three steps of the proof of \cref{thm:hyperplanes}.

\noindent \emph{Step $1'$.} For an assignment $\sigma$, let $E_\sigma$ be the set of $\omega \in \R^N_{++}$ for which there is $p\in \R^N$ such that, for each $i\in N$, with $m_i = \omega_i + p_i - p_{\sigma(i)}$,
\begin{enumerate}[label=(\roman*), itemsep=0pt, topsep=2pt]
\item $m_i \geq 0$, and
\item for each $j \in N$ and each  $m' \in \R_+$, if $u_i(m',j) > u_i(m_i,\sigma(i))$, then $m' + p_j > \omega_i + p_i$.
\end{enumerate}
This is the set of positive endowments at which there is a competitive
equilibrium with the assignment $\sigma$.
Since every agent spends her income at a  competitive equilibrium, she
consumes  $m_i$ units of money. So,  (i) says that
$(m,\sigma)$ is an allocation at which each agent can afford her
bundle, and (ii) says that any better bundle costs more than her income.

The set $E_\sigma$ is described by a condition on $\omega$ that is
built with linear inequalities and logical relations involving
definable sets and functions. It is therefore a definable set by (D1). 

\emph{Step $2'$.} $\mathcal E^u \cap \R^N_{++}$ is the union of the
sets $E_\sigma$ over the finitely many assignments $\sigma$. So it is
definable, as is its complement in $\R^N_{++}$,  $\mathcal F^u$.

\emph{Step $3'$.} By \cref{thm:densexist}, $\mathcal F^u$ has empty
interior. So, by (D2), it is nowhere dense and has Lebesgue measure zero.
\end{proof}

\sixstar{} extends the first part of \cref{thm:hyperplanes} to more
utilities, with a weaker description of $\mathcal F^u$.\footnote{The key step in the proofs of our existence results
  (\cref{lem:smalltransfers}) uses only transfers that add up to
  zero. So our arguments lead to the corresponding conclusions
  relative to each simplex of money endowments with a given positive
  total.}

The proof of   \cref{thm:hyperplanes}
used the fact that every semilinear set  is a finite union of convex sets, and if it  has
empty interior then not only does it have measure zero, but it is
also contained in finitely many  hyperplanes.
A definable set with
empty interior need not be contained  in finitely many hyperplanes: a circle in the  plane is semialgebraic.
The second part of
\cref{thm:hyperplanes}, on the space of economies, is also
specific to quasi-linear utilities.

If we were to drop the assumption of definability on utilities, and
consider any profile $u$ of  utilities that are continuous and
strictly increasing in money, then we can only show that $\mathcal
E^u$ is dense (\cref{thm:densexist}). The proof of \sixstar{} does not extend since  $\mathcal F^u$ could have infinitely
many connected components.\footnote{An example is available upon
  request.}   Yet, we do not have an example where it has positive measure.

\begin{remark}\label{rem:bipartite}
Our results apply to bipartite markets in which each seller owns one
item, and each buyer owns none, consumes at most one, and has an
exogenously fixed income. To see this, endow each buyer with a dummy
item. 
Suppose that each seller is indifferent between any two items other
than her own when they come with the same amount of money.
Suppose also that  each buyer weakly prefers a bundle containing a real item
to one containing a dummy item if the amount of money is the
same. 
Finally, suppose that no seller's own item is a bad for her at any
amount of money.
At a competitive
equilibrium of this economy, all dummy items have the same price, and
the prices of the sellers' items, net of it, clear the bipartite
market. 
Conversely, market-clearing prices of the bipartite market, with a
price of zero for each dummy item, form a competitive equilibrium of
this economy. So, by \cref{thm:densexist}, \cref{thm:hyperplanes} and
\sixstar, a competitive equilibrium of the bipartite market exists on
a dense set of money endowments, and for generic money endowments if
utilities are definable. If utilities are quasi-linear, the sellers'
money endowments play no role, and the profiles of buyers' valuations
and  budgets at
which no competitive equilibrium exists are contained in finitely
many hyperplanes by the same arguments as above, applied to the appropriate subspace of valuations.
\end{remark}

\section{Discussion}\label{sec:discussion}

\subsection{Consumption of multiple items}\label{sec:multi}

This paper has been about a setting where each agent is endowed with
one item and consumes one item. There is a large literature on markets
where agents may consume or trade several items.
In such settings, if agents view items as substitutes (or an
appropriate generalization)  and  budget
constraints do not bind, then as in the
one-in-one-out case, competitive equilibrium  exists
\citep{kelsocrawford1982ecta,gulstacchetti1999jet,sunyang2006ecta,baldwinetal2023jpe}.
Moreover, if  preferences  are ``fully
substitutable'' and quasi-linear then  competitive equilibria exist
and correspond to the stable outcomes \citep{hatfieldetal2013jpe}. Of
course, such restrictions on preferences are necessary, in a certain
sense,  for the existence of a competitive equilibrium, even without
budget constraints that can bind
\citep{gulstacchetti1999jet,hatfieldetal2013jpe,baldwinklemperer2019ecta}. 

A budget constraint does two things in the multi-item model.
First, as in our setting, it can prevent an agent from competing on
price. An agent who demands an item at a price equal to her income
cannot bid more, and at any higher price she cannot buy at all. Her
demand changes abruptly, with no price at which she is indifferent.
This is the source of nonexistence in our model, where each agent
consumes one item and substitutability is not an issue. Second, it
changes the pattern of substitution in demand, even if valuations are
additive: an agent who can no longer afford a pair of items may
switch to a different item, so a higher price for one item of the
pair lowers her demand for the other. It is therefore not enough to
rule out 
complementarity in valuations: the constraint itself can make demand
violate gross substitutability.

Our main results (\cref{thm:densexist}, \cref{thm:hyperplanes} and
\sixstar{}) concern the first effect. The second can rule out
equilibrium robustly. \cite{jagadeesanteytelboym2023} give an example
where a buyer whose preferences satisfy net substitutability buys two
items when she can afford both and neither when she can afford only
one, and no competitive equilibrium exists on an open set of money
endowments. So the counterpart of \cref{thm:densexist} is false when
agents consume several items. The buyer's utility in that example is
not quasi-linear, and whether a counterpart of \cref{thm:hyperplanes}
holds for quasi-linear utilities with substitutable, or even
additive, valuations remains open.

Even our earlier results (\cref{thm:strictequivalence}) are specific to the one-item setting.
The set of strict core allocations may be strictly larger than the set
of competitive equilibrium allocations \citep[see][]{hatfieldetal2013jpe}. A
simple example demonstrates this: A  seller owns two
identical items that are worth nothing to her. A buyer values one of
them at 10 and both at 14, and has more than 14 units of
money. Utilities are quasi-linear. In the strict core, the buyer
receives both items and pays any amount between 0 and 14. In a
competitive equilibrium, she buys the second item only if its price is
at most 4, so she pays at most 8 for the two. Budget constraints play
no role here. At prices that sum to more
than 8, the buyer demands only one item, not both. In the
one-item setting there is no part of a trade to drop, and the strict
core is the right counterpart of competitive equilibrium. Our proof
techniques (the blocking graph in particular) are specific to the
one-in-one-out setting and analysis of more general settings would
need different techniques.

\subsection{Economies without money}\label{sec:nomoneydisc}

\cite{quinzii1984ijgt} contrasts two kinds of model. In the model of
\cite{shapleyscarf1974jme}, where there is no money, a weak core
allocation need not be a competitive equilibrium allocation.
On the other hand,  each weak core allocation is a competitive
equilibrium allocation (under suitable assumptions on utilities)  when agents are endowed with positive amounts
of money (her Theorem 3). She 
attributes the contrast to the definition of the core: with only
indivisible items, a weak core allocation need not be Pareto
efficient. The   $\omega = 0$ case of our model shows that the
definition of equilibrium matters as well. In this case, no agent
consumes money at any allocation, and an allocation  is fully described
by an assignment. There are two ways one may interpret the absence of
money.
In the first,
there is  \emph{literally} no   divisible good:
agents consume items and nothing else as in
\cite{shapleyscarf1974jme}. In the second,
agents value the divisible good but none is available within the
market. This is our
model with $\omega = 0$.
Though we refer to it as money, it can be any
other divisible good.   The set of allocations is the same in these
two interpretations and a
coalition 
can only reassign the items that its members own. Thus, the strict and
weak cores are the same across them. However, the notion of an
equilibrium differs.

In the first interpretation, prices are only a unit of account and every
agent's consumption set is only $N$. Each agent
compares the items that cost no more than her own, and consumes one
that she likes best among them. We call this an \emph{ordinal}
competitive equilibrium. The top trading cycles algorithm (with
arbitrary tie-breaking where needed) finds one
\citep{shapleyscarf1974jme}.
However, ordinal competitive equilibrium  decentralizes neither notion of the  core. The strict core
is contained in the set
of ordinal competitive equilibrium allocations \citep{wako1984jme},
which is contained in the weak core \citep{shapleyscarf1974jme}, and
each inclusion may be strict
(\cref{ex:nomoney1,ex:nomoney2} in \cref{sec:nomoney}).\footnote{\cite{wako1991esq} shows
  that the first inclusion is an equality if and only if
all ordinal competitive equilibrium allocations give each agent the
same utility, as is the case if preferences are strict
\citep{rothpostlewaite1977jme}.}

In the second interpretation of the $\omega = 0$ case, the notions
defined in this paper are relevant because 
agents' preferences are over $ \R_+ \times N$ even  though
feasibility restricts them to bundles with no money. Thus, an agent who
consumes an item that costs less than her 
own would prefer to keep the difference.
This means an item that is as good as the one she consumes and costs less than
the one she is endowed with is a strict improvement over her bundle. 
Each
competitive equilibrium is an ordinal competitive equilibrium, but the
converse fails. By \cref{thm:strictequivalence} \citep{wako1991ier}, the competitive
equilibrium allocations are exactly the strict core. So prices
decentralize the strict core as soon as income that is not spent is
valued, even if no agent has any to spend.
Thus, the contrast that \cite{quinzii1984ijgt} describes is not only due
to the definition of the core. With the strict core in place of the
weak core, the ordinal competitive equilibrium still does not
decentralize it, and the competitive equilibrium of her model does.
Quasi-equilibrium, in contrast, says very little. If every item has
the same price, then the only bundles in any agent's budget set are
ones containing zero money and no bundle is \emph{strictly} affordable. So every individually rational allocation is a quasi-equilibrium allocation.
 This is why the equivalence part of
\cref{thm:weakequivalence} requires agents to have positive endowments
of money. Altogether, we have the following summary of how these
concepts are related:
\begin{align*}
\text{strict core} &= \text{competitive equilibrium allocations} \\
&\subseteq \text{ordinal competitive equilibrium allocations} \\
&\subseteq \text{weak core} \\
&\subseteq \text{quasi-equilibrium allocations}
 = \text{individually rational allocations},
\end{align*}
where the last inclusion may also be strict (\cref{ex:nomoney3} in \cref{sec:nomoney}).

The second welfare theorem is also meaningful under the second
interpretation of the $\omega = 0$ case.
By \cref{thm:swt}, an allocation is Pareto efficient if and only if it
is a competitive equilibrium allocation after some transfers. Each
agent's transfer is the price of the item that she consumes minus the
price of the item she is endowed with, so no agent consumes money after the transfers
either.
By \cref{thm:densexist}, a competitive equilibrium exists at
money endowments arbitrarily close to zero.

In practice, the first interpretation is the less plausible of the two. It requires that
nothing divisible can be exchanged at all. A ban on transfers
does not ensure this. If agents value money (or, as noted above, any
divisible good) and some can
pass between 
them, perhaps outside the regulated market, then  the appropriate
interpretation is  the second one.

\subsection{Computation}\label{sec:computation}

When  budget constraints do not bind, demand is well
behaved. Specifically, it is monotonic in prices: raising the price of
an item, while all else remains equal,  does not decrease demand for
other items. For two sided markets, this leads to  equilibrium prices
forming a lattice \citep{shapleyshubik1971ijgt,demangegale1985ecta}.
Because demand is monotonic,  procedures that  raise the prices of
overdemanded items therefore converge to an equilibrium
\citep{crawfordknoer1981ecta,kelsocrawford1982ecta,demangegalesotomayor1986jpe,heringszhou2022ier}. 

This feature of demand breaks down in our setting because an agent's
income includes the price of her item. When that price increases, she may drop an item
whose price has not changed in favour of one that she could not afford
before. So algorithms that sequentially raise prices on overdemanded
items do not necessarily converge to equilibrium prices. 

Our results (\cref{lem:corecycle,lem:priceconstruction})  do provide
some useful computational tools. Given an allocation, once
compensations are computed, they reduce  membership in either core,
and the construction of supporting prices, to the computation of
shortest paths in the blocking graph.\footnote{The complexity of
  computing compensations depends on the utilities. It is easy for
  quasi-linear or piecewise linear utilities.}
The problems of computing an allocation in either core, for arbitrary endowments of money, remain open.

\subsection{Large markets}\label{sec:large}

In the classical  exchange model, the core is in general
larger than the set of competitive equilibrium allocations, which is generically
finite \citep{debreu1970ecma}, and it shrinks to that
set as the economy is replicated \citep{debreuscarf1963ier}. 

In our model there is nothing to shrink. By
\cref{thm:strictequivalence}, the strict core is the set of
competitive equilibrium allocations even in small
economies.
Replication does not make the set of competitive equilibria small
either, regardless of budget constraints. Consider a simple example.
Utilities are quasi-linear, $n = 2$ and $\omega = (1,1)$. Agent 1
values item 2 at one more than her own, and agent 2 values the two
items equally. For each $p \in [0,1]$, the exchange of items with
agent 1 paying $p$ is a competitive equilibrium. These
equilibria each give a different division of the gains from trade,
and a continuum of them persists at each nearby profile of valuations
and money endowments. A continuum also persists with replication,
even if we subsequently perturb the replicated agents' valuations and
money endowments.

In the classical exchange model, replication allows us to study
large-market incentives
\citep{RobertsPostlewaite:Econometrica1976}. This is not true of our
model, since a continuum of equilibria remains. The gains from
misreporting preferences depend on equilibrium selection even in
large replica economies. Our results say only as much about large
markets as they do about small ones. One approach to large markets
would be to grow them by drawing agents at random, rather than by
replication.
The question of what conditions on the distribution
of preferences  lead to a shrinking set of equilibria remains open.

\appendix

\section{Proofs for Section~\ref*{sec:eff}}\label{sec:effproofs}

 At the inefficient quasi-equilibrium of \cref{ex:emptycore}, the pairs consisting of either agent 2 or 3 with item 1 are both constrained. In general,
such constrained pairs are the only source of inefficiency at a quasi-equilibrium allocation.

\begin{lemma}\label{lem:efficiency}
Let $(p,x)$ be a quasi-equilibrium with $x = (m,\sigma)$, and let $x' = (m',\sigma')$ be an allocation that Pareto dominates $x$. Then
\begin{enumerate}[label=(\roman*), itemsep=0pt, topsep=2pt]
\item For each $i \in N$, $m'_i = \omega_i + p_i - p_{\sigma'(i)}$.
\item For each $i \in N$, if $u_i(x'_i) > u_i(x_i)$, then $m'_i = 0$ and $(i,\sigma'(i))$ is a constrained pair at $x$.
\item $(p,x')$ is a quasi-equilibrium.
\end{enumerate}
\end{lemma}

\begin{proof}
The compensations and constrained pairs below are those at $x$.

(i) Let $i \in N$. Since $x'$ Pareto dominates $x$, $u_i(x'_i) \geq u_i(x_i)$. By \cref{obs:compensations}, $m'_i \geq m_{i\sigma'(i)}$. In particular, $m_{i\sigma'(i)} < +\infty$.  By \cref{lem:equilibrium-star}(i),
\begin{equation}\label{eq:efficiency}
m'_i + p_{\sigma'(i)} \geq m_{i\sigma'(i)} + p_{\sigma'(i)} \geq \omega_i + p_i .
\end{equation}
Then $\sum_{j \in N} (m'_j + p_{\sigma'(j)}) \geq \sum_{j \in N} (\omega_j + p_j)$. The reverse inequality holds since $\sigma'$ is a permutation and $\sum_{j \in N} m'_j \leq \sum_{j \in N} \omega_j$. So both inequalities in \eqref{eq:efficiency} hold with equality. Thus $m'_i = \omega_i + p_i - p_{\sigma'(i)}$ and $m'_i = m_{i\sigma'(i)}$.

(ii) Suppose $u_i(x'_i) > u_i(x_i)$. If $(i,\sigma'(i))$ is not constrained, then $m'_i > m_{i\sigma'(i)}$ by \cref{obs:compensations}, contradicting (i). So $(i,\sigma'(i))$ is constrained, and $m'_i = m_{i\sigma'(i)} = 0$.

(iii) By (i), for each $i \in N$, $x'_i \in B_i(p)$. Let
$(m''_i,j) \in X$ be such that $u_i(m''_i,j) > u_i(x'_i)$. Then
$u_i(m''_i,j) > u_i(x_i)$. Since $(p,x)$ is a quasi-equilibrium,
$(m''_i,j) \notin B^\circ_i(p) \cup \{(\omega_i,i)\}$. So $(p,x')$ is
a quasi-equilibrium.

\end{proof}

By \cref{lem:efficiency}, a Pareto improvement on a quasi-equilibrium allocation is
a redistribution of items at the same prices. The only agents who gain are those who form
a constrained pair with the item they receive, and each of them spends her entire income
on it.

\begin{proof}[Proof of \cref{thm:eff}]
Suppose $x = (m,\sigma)$ is not efficient, and let $x' = (m',\sigma')$ be an allocation that Pareto dominates~$x$. Let $i_1 \in N$ be such that $u_{i_1}(x'_{i_1}) > u_{i_1}(x_{i_1})$. Since $\sigma$ and $\sigma'$ are permutations, there are distinct agents $i_1,\dots,i_s$ such that for each $t = 1,\dots,s$ with $i_{s+1} = i_1$, $\sigma(i_{t+1}) = \sigma'(i_t)$.  By \cref{lem:efficiency}(ii), $(i_1,\sigma'(i_1))$ is constrained at $x$. Since $(i_1,\sigma(i_1))$ is not constrained, $\sigma'(i_1) \neq \sigma(i_1)$, so $s \geq 2$. By \cref{lem:efficiency}(i), for each $t = 1,\dots,s$, $x'_{i_t} = (\omega_{i_t} + p_{i_t} - p_{\sigma(i_{t+1})},\, \sigma(i_{t+1})) \in B_{i_t}(p)$. Since $u_{i_t}(x'_{i_t}) \geq u_{i_t}(x_{i_t})$, with strict inequality for $t = 1$, $i_1,\dots,i_s$ is a fixed-price improving cycle at $(p,x)$. So $(p,x)$ is not trade-proof.

Suppose $i_1,\dots,i_s$ is a fixed-price improving cycle at
$(p,x)$. When the cycle is executed, each $i_t$ receives the bundle
$(\omega_{i_t}+p_{i_t}-p_{\sigma(i_{t+1})},\, \sigma(i_{t+1})) \in
B_{i_t}(p)$. Since, for each $i \in N$, $m_i = \omega_i + p_i
  - p_{\sigma(i)}$, the agents in the cycle consume the same total
amount of money as before: 
\[
\sum_{t=1}^s (\omega_{i_t} + p_{i_t} - p_{\sigma(i_{t+1})}) = \sum_{t=1}^s (\omega_{i_t} + p_{i_t} - p_{\sigma(i_t)}) = \sum_{t=1}^s m_{i_t}.
\]
The other agents keep their bundles. So the result is an allocation. Each agent in the cycle is at least as well off as at $x$, and at least one is strictly better off. So $x$ is not efficient.
\end{proof}

\section{Economies without money}\label{sec:nomoney}

We give details of examples and concepts that we refer to in
\cref{sec:nomoneydisc} here.

\bigskip
\paragraph{Ordinal competitive equilibrium \citep{shapleyscarf1974jme}.} An \emph{ordinal competitive equilibrium} is a pair consisting of 
a price vector $p$ and an
assignment $\sigma$ such that 
for each $i \in N$, $p_{\sigma(i)} \leq p_i$ and, for each $j \in N$
such that $p_j \leq p_i$, $u_i(0, \sigma(i)) \geq u_i(0, j)$.

At $\omega = 0$, our definition of a competitive equilibrium 
requires, for each $j\in N$ such that $p_j \leq p_i$,
$u_i(0,\sigma(i)) \geq u_i(p_i - p_j, j)$. So each competitive
equilibrium is an ordinal competitive equilibrium. The converse,
however, is not generally true.

\paragraph{Barter-free quasi-equilibrium.} Let $\omega\in\R^N_+$ and
fix an allocation $x$. A \emph{barter cycle} at $x$ is a cycle of its
blocking graph that has two or more agents and consists only of
constrained edges. Each agent of a barter cycle prefers the item of
the next agent, with no money, to her own bundle. So these agents can
exchange the items that they are endowed with along the cycle, without
money, and each gains. A quasi-equilibrium $(p,x)$ is
\emph{barter-free} if there is no barter cycle at $x$.

\begin{proposition}\label{prop:barterfree}
For each $\omega\in\R^N_+$, the weak core is the set of allocations of
barter-free quasi-equilibria. If at most one agent is endowed with no
money, each quasi-equilibrium is barter-free.
\end{proposition}
\begin{proof}
By \cref{lem:equilibrium-star}(i) and \cref{lem:priceconstruction}(i),
$x \in A(N)$ is a quasi-equilibrium allocation if and only if its
blocking graph has no cycle of negative length and no pair $(i,i)$ is
constrained. By \cref{lem:corecycle}(i), $x$ is in the weak core if
and only if its blocking graph has no cycle of negative length and no
cycle that consists only of constrained edges. A cycle that consists
only of constrained edges either has one agent, in which case it is a
constrained pair $(i,i)$, or is a barter cycle. This proves the first
statement. For the second, the length of a barter cycle is the sum of
$-\omega_i$ over its agents. If at most one agent is endowed with no
money, then some agent of the cycle is endowed with money, and this
length is negative. The blocking graph of a quasi-equilibrium
allocation has no cycle of negative length.
\end{proof}

So barter-free quasi-equilibrium decentralizes the weak core at each
$\omega\in \R_+^N$, as competitive equilibrium decentralizes the strict core.
The second requirement is not one on prices. A barter cycle is a
coalition that strictly blocks without using money. The content of
\cref{prop:barterfree} is that these are the only such coalitions that
prices do not deal with, and that their members are endowed with no
money. At $\omega = 0$, prices do nothing: the equilibrium part of
the definition only yields individual rationality, and the absence of barter
cycles is the rest of the definition of the weak core.

Let $\omega = 0$. The following three examples show that
each inclusion in \cref{sec:nomoneydisc} may be strict.

\begin{example}\label{ex:nomoney1}
Let $n = 2$. Agent 1 is indifferent between the two items. Agent 2
prefers item 1. The allocation without trade is an ordinal competitive
equilibrium allocation, supported by any prices such that $p_1 > p_2$.
It is not in the strict core: if the agents exchange items, agent 2
gains and agent 1 does not lose. It is not a competitive equilibrium
allocation. Agent 2 must be unable to afford item 1, so $p_1 > p_2$.
Then agent 1 prefers the bundle $(p_1 - p_2, 2)$ to her own.
\end{example}

\begin{example}\label{ex:nomoney2}
Let $n = 3$. Preferences over items are strict. Agent 1 ranks item 2
first. Agent 2 ranks item 1 first, item 3 second, and her own last.
Agent 3 ranks item 1 first. Consider the assignment
$\sigma = (2, 3, 1)$. Agents 1 and 3 consume the items that they rank
first, so neither is part of a coalition that strictly blocks. Agent 2
prefers the item that she consumes to the one that she is endowed
with. So the allocation is in the weak core. It is not an ordinal
competitive equilibrium allocation. Each agent must afford the item
that she consumes, so the three prices are equal. Then agent 2 can
afford item 1.
\end{example}

\begin{example}\label{ex:nomoney3}
Let $n = 2$. Each agent prefers the item of the other. The allocation
without trade is individually rational, and so is a quasi-equilibrium
allocation. The two agents form a barter cycle, so it is not in the
weak core.
\end{example}
\setstretch{0.9}
\bibliographystyle{ecta}
\bibliography{references}

\end{document}